\documentclass[12pt,a4paper]{article}

\usepackage[T1]{fontenc}
\usepackage[utf8]{inputenc}
\usepackage{lmodern,amsmath,amssymb,amsthm,booktabs,array,enumitem,microtype}
\usepackage[a4paper,margin=2.5cm]{geometry}
\usepackage{setspace}
\usepackage{xurl}
\usepackage[round,authoryear]{natbib}
\usepackage{xcolor}
\usepackage{tikz}
\usetikzlibrary{arrows.meta,positioning,calc}
\usepackage[unicode,bookmarksnumbered,colorlinks=true,linkcolor=blue!45!black,citecolor=blue!45!black,urlcolor=blue!45!black]{hyperref}
\allowdisplaybreaks[2]
\newtheorem{theorem}{Theorem}
\newtheorem{proposition}{Proposition}
\newtheorem{lemma}{Lemma}
\newtheorem{corollary}{Corollary}
\theoremstyle{definition}
\newtheorem{definition}{Definition}
\newtheorem{example}{Example}

\DeclareMathOperator{\TTC}{TTC}
\DeclareMathOperator{\SD}{SD}

\hypersetup{
 pdftitle={Do small-coalition tests suffice in efficient assignment?},
 pdfauthor={Siwei Chen},
 pdfsubject={Coalitional incentives and Pareto efficiency in deterministic object assignment},
 pdfkeywords={group strategy-proofness, non-bossiness, Pareto efficiency, object assignment, single-peaked preferences, Top Trading Cycles}
}

\renewenvironment{abstract}
 {\begin{center}\bfseries Abstract\end{center}\noindent\ignorespaces}
 {\par}

\title{\bfseries Do small-coalition tests suffice in\\efficient assignment?}
\author{Siwei Chen\thanks{Lingnan College, Sun Yat-sen University, Guangzhou, China.
Email: \href{mailto:chensw6@mail.sysu.edu.cn}{chensw6@mail.sysu.edu.cn}.
ORCID: \href{https://orcid.org/0000-0002-8486-2251}{0000-0002-8486-2251}.}}
\date{}

\begin{document}
\maketitle

\begin{abstract}
In deterministic job assignment without monetary transfers, individual strategy-proofness and physical non-bossiness together prevent any single misreporter from helping herself and any group of honest beneficiaries without loss. We study when verifying immunity up to one misreporter, or up to a fixed number of misreporters, guarantees full strong group strategy-proofness as workers rank distinct job locations on a line by public quality less commuting distance. First, without Pareto efficiency, the one-misreporter test suffices on arbitrary feasible assignment sets whenever at most one worker's admissible location interval (excluding ties) spans a point where two job comparisons reverse simultaneously, and this condition is necessary on capacity markets with common public qualities. Second, on balanced one-seat markets where every worker has full-line preferences and every job can be a strict top choice, profilewise Pareto efficiency restores one-misreporter sufficiency across all population sizes whenever at most one double reversal and no higher coincidence occurs. Third, on balanced equally spaced full-line grids (and under suitable arbitrarily close, pairwise distinct public qualities), for any target of two or more misreporters and any market at least four times as large, some efficient, strategy-proof, non-bossy rule leaves assignments unchanged whenever fewer misreporters weakly gain yet admits strict collusion at that target. From eight jobs onward, uniform verification on grids requires testing at least one quarter of the workforce, rounded down, and across equal-quality full-line layouts without higher coincidences, two double reversals are minimal for failure.
\end{abstract}

\par
\bigskip

\section{Introduction}\label{sec:intro}

In deterministic job assignment without monetary transfers, a mechanism designer routinely checks two individual-level properties. No worker should profit by misreporting her preferences (strategy-proofness), and no worker should alter another worker's assigned job without changing her own (physical non-bossiness). Under strict preferences, these two requirements are logically equivalent to immunity against coalitions with a single actual misreporter: no lone worker can misreport so that she and any group of truthful beneficiaries all weakly gain with at least one strict improvement (Section~\ref{sec:model}).

More generally, a bounded-mover test checks immunity against coalitions in which at most a given number of workers actually change their reports while any number of truthful partners may also benefit. Individual incentives plus non-bossiness form the first rung of this ladder, two-mover immunity forms the second, and full strong group strategy-proofness sits at the top. When every chosen assignment must also be profilewise Pareto efficient, two progressive questions govern mechanism verification. First, under what market primitives does the entire ladder collapse at the first rung, so that individual incentives and non-bossiness already guarantee full group strategy-proofness? Second, when the first rung fails even among Pareto-efficient rules, can checking coalitions up to some fixed number of misreporters ever suffice as the market grows?

The answers depend on which preference rankings the physical environment lets workers express. Suppose each worker values a job at its public quality minus commuting distance from her ideal location along a line, with tied ideal points excluded. Consider four workers and four equal-quality one-seat jobs placed at locations $0, 4, 6$, and $9$, labeled $0, 1, 2$, and $3$ from left to right. As a worker's ideal location moves rightward across the line, pairwise comparisons flip one at a time. The outer pair $(0,3)$ flips at midpoint $4.5$, the inner pair $(1,2)$ flips at midpoint $5$, and ideal points between $4.5$ and $5$ generate the strict ranking $1230$ (listing jobs from best to worst). On $(0,4,6,9)$, the ladder collapses at one misreporter even without Pareto efficiency: every strategy-proof, non-bossy rule is strongly group strategy-proof.

Now move job $3$ from location $9$ to location $10$. Both midpoints merge at $5$, deleting the single strict ranking $1230$ from the domain. Without Pareto efficiency, losing that one ranking breaks the one-misreporter test. Two workers whose admissible intervals straddle $5$ can condition each other's two-job menu on the reported side of $5$, offering the outer pair $(0,3)$ on one side and the inner pair $(1,2)$ on the other, so both strictly gain by jointly misreporting across $5$. Imposing profilewise Pareto efficiency, however, completely restores first-level collapse on $(0,4,6,10)$.

Pareto efficiency does not keep small-coalition tests sufficient once multiple symmetric segments coexist in a larger market. Consider twelve workers and twelve equal-quality one-seat jobs at the equally spaced grid locations $0, 1, \ldots, 11$, grouped into three contiguous four-job blocks starting at $0, 4$, and $8$. Section~\ref{sec:hierarchy} constructs an explicit deterministic rule on the full-line strict distance domain that satisfies profilewise Pareto efficiency, strategy-proofness, and physical non-bossiness. Under this rule, any deviation by one or two misreporters in which neither misreporter loses---even if truthful bystanders stood to gain---leaves the entire twelve-worker assignment unchanged. Yet when one worker in each block has true ideal point $1.25, 5.25$, or $9.25$ while the other three workers in her block sit $0.5$ units to the left and $0.5$ units to the right, those three workers can jointly misreport $1.75, 5.75$, and $9.75$, strictly reducing every misreporter's commuting distance from $1.25$ to $0.75$ (Table~\ref{tab:g12-intro}).

\begin{table}[t]
\centering
\caption{Three-mover profitable collusion on twelve equally spaced equal-quality jobs ($0$ through $11$) under an efficient, strategy-proof, non-bossy rule that leaves the entire assignment unchanged whenever at most two workers misreport and none of them loses.}\label{tab:g12-intro}
\smallskip
{\setlength{\tabcolsep}{4.3pt}
\begin{tabular}{@{}lccccc@{}}
\toprule
Misreporter & True location & Reported location & Old job & New job & True distance \\
\midrule
Block 1 (worker 0) & $1.25$ & $1.75$ & $0$ & $2$ & $1.25 \to 0.75$ \\
Block 2 (worker 4) & $5.25$ & $5.75$ & $4$ & $6$ & $1.25 \to 0.75$ \\
Block 3 (worker 8) & $9.25$ & $9.75$ & $8$ & $10$ & $1.25 \to 0.75$ \\
\bottomrule
\end{tabular}
}
\end{table}

Crucially, the minimum number of misreporters needed to manipulate an efficient rule is a property of the mechanism rather than a single constant of the market. On the exact same twelve-job equally spaced market, our results exhibit three profilewise Pareto-efficient, strategy-proof, non-bossy rules sitting at distinct levels of the coalitional ladder. Fixed-priority serial dictatorship admits no profitable coalition of any size. Our two-block rule passes the one-mover test and fails at two movers. Our three-block rule in Table~\ref{tab:g12-intro} passes all one- and two-mover tests and fails at three movers.

Scaling this construction up to $n$ equally spaced jobs shows that no fixed coalition-size test can substitute for full group strategy-proofness. For every $n\ge 8$, any uniform mover-count test certifying strong group strategy-proofness across all Pareto-efficient, strategy-proof, non-bossy rules on the $n$-job equally spaced grid must inspect coalitions of at least one quarter of the workforce, rounded down. Perturbing the twelve grid locations clarifies what drives this hierarchy: breaking all midpoint coincidences restores one-mover sufficiency even without efficiency, whereas preserving a single double midpoint breaks one-mover sufficiency without efficiency yet restores it under Pareto efficiency.

Three facts about parameter genericity place these coincidences in perspective. First, under freely perturbed continuous locations and qualities, coincident reversal points lie on finitely many proper hyperplanes of Lebesgue measure zero. Second, our distinct-quality hierarchy on equally spaced grids preserves exact within-block linear quality balances, demonstrating that identical job qualities are unnecessary rather than claiming manipulability on an open parameter set. Third, exact equally spaced grids arise directly by institutional design, most notably in shift scheduling when an employer posts uniform shift start times (say every thirty minutes) of equal baseline quality along the clock.

Beyond institutional grids, comparing $(0,4,6,9)$ with $(0,4,6,10)$ reveals why hyperplane coincidences matter conceptually for general mechanism design. Every strict distance ranking on a finite market holds on a nonempty open interval of ideal locations, so a small generic perturbation keeps every original ranking while inserting previously unexpressible rankings such as $1230$. If a manipulable rule on the coincident market could be extended to the perturbed domain while preserving strategy-proofness, non-bossiness, and all original outcomes, the old manipulation would persist, contradicting generic safety. Deleting a single expressible ranking thus enlarges the set of individually incentive-compatible rules to admit collusive ones, and our results measure how much of that lost preference expressiveness Pareto efficiency can replace.

Our analysis proceeds along a unified logical chain. Section~\ref{sec:model} establishes the equivalence between strategy-proofness plus physical non-bossiness and strong one-mover group strategy-proofness, and proves that for any deterministic strategy-proof, physically non-bossy rule on a quality--commuting domain, every strong bounded-mover breach reduces to a strict gain by no more actual misreporters (Proposition~\ref{prop:movers}). Section~\ref{sec:no-pe} characterizes first-level collapse without efficiency: having at most one worker's admissible location interval (excluding ties) span a simultaneous reversal suffices on arbitrary feasible assignment sets and is necessary on common-quality capacity markets (Theorem~\ref{thm:primitive}), proved via a rule-by-rule extension to a rich product domain within the rule's original range (Proposition~\ref{prop:extension}).

Section~\ref{sec:single-midpoint} proves that on balanced one-seat markets with full-line support and top-reachable common public qualities, profilewise Pareto efficiency restores first-level collapse across arbitrary populations whenever at most one double reversal and no triple or higher coincidence occurs (Theorem~\ref{thm:single-midpoint}). Safety extends to heterogeneous single-peaked subdomains and vacancy markets (Corollaries~\ref{cor:heterogeneous} and~\ref{cor:vacancies}), whereas relaxing full-line support or top-reachability yields three sharp failure boundaries: a single-ranking breakpoint on four-job common intervals (Proposition~\ref{prop:four-breakpoint}), an existential single-worker interval restriction at any coincident reversal (Proposition~\ref{prop:one-restricted}), and an exact occupancy criterion under common two-job vertical quality tiers (Proposition~\ref{prop:tiers}).

Section~\ref{sec:hierarchy} establishes the arbitrary-order coalitional hierarchy on equally spaced grids and under arbitrarily close, pairwise distinct, top-reachable public qualities (Theorem~\ref{thm:hierarchy}). Theorem~\ref{thm:single-midpoint} at four jobs is an active building block of this negative construction: it guarantees that each four-job block's local endowment rules are completely group strategy-proof in isolation. Collusion emerges only because each block's shared one-bit outcome signal selects the preceding block's endowment rule around a directed ring prior to market-wide Shapley--Scarf Top Trading Cycles, which executes zero trades at the collusion profile. Combining Theorem~\ref{thm:single-midpoint} with a two-block eight-job layout and counterexample lifting shows that across balanced equal-quality full-line markets without triple or higher coincidences, two double coincidences are the exact minimum required for failure at every size of eight or more (Corollary~\ref{cor:two-coincidences}). Section~\ref{sec:conclusion} concludes, and Appendices~\ref{app:ties}--\ref{app:hierarchy} contain all omitted proofs.

\subsection{Related literature}\label{subsec:literature}

On the unrestricted strict preference domain in single-unit object assignment, \citet{papai} proved that strategy-proofness plus non-bossiness implies group strategy-proofness and characterized hierarchical exchange rules. \citet{pyciaunver} generalized trading cycles with endogenous control rights to broader discrete exchange environments. On restricted domains, three prominent richness conditions recover individual-to-group equivalence: one-point and two-point connectedness on Cartesian domains \citep{alva}, richness together with joint monotonicity and respectfulness for weak group strategy-proofness in private-good economies \citep[Definition~4 and Theorem~1]{bbm16}, and minimally rich single-peakedness requiring both extreme left-first and right-first rankings at every peak \citep[Definition~3.1 and Proposition~4.1]{mandalroy}.

Even the simplest no-coincidence commuting market $(0,4,6,9)$ violates all three of these domain-richness conditions simultaneously. Its full-line strict domain consists of the seven rankings $0123$, $1023$, $1203$, $1230$, $2130$, $2310$, and $3210$. Whereas shifting job~$3$ from $9$ to $10$ deletes $1230$, the single-peaked ranking $2103$ is already absent on $(0,4,6,9)$:
\begin{itemize}[leftmargin=1.8em,nosep]
\item Two-point connectedness \citep[Section~3.1]{alva} fails for $1203$ and $2130$ (where $2$ beats $0$ in $1203$): any single-peaked---and hence any admissible commuting---ranking placing $2$ first while keeping the strict upper contour set of $0$ inside $\{1,2\}$ must equal $2103$.
\item Richness in \citet[Definition~4]{bbm16} fails for the same pair $1203$ and $2130$: raising $2$ to the top while preserving both upper and lower contour sets of $0$ uniquely requires $2103$.
\item Minimal richness in \citet[Definition~3.1]{mandalroy} fails at peak $2$, whose left-first single-peaked order is $2103$, and no axis relabeling avoids this omission because the opposite orders $0123$ and $3210$ pin the axis up to reflection.
\end{itemize}
Theorem~\ref{thm:primitive} therefore cannot be deduced directly from existing rich-domain theorems. Proposition~\ref{prop:extension}'s rule-by-rule extension to a rich product domain bridges the gap from commuting preferences to \citet{alva}'s rich-domain equivalence.

A smaller literature examines coalitional tests of bounded size. \citet{bbm10} established sufficient conditions for individual-to-group equivalence through sequential inclusion and obtained a partial converse in social choice, outlining private-good and non-bossiness directions in their Section~6. Their earlier working paper \citep[Section~5, Example~4]{bbm09wp} defined bounded-size group strategy-proofness and noted a three-agent voting manipulation that violates Pareto efficiency. \citet[Example~3]{alva} gave an inefficient pairwise strategy-proof rule manipulated by a three-agent coalition with two actual misreporters when one-point connectedness fails. \citet[Theorem~2]{shinozaki25} showed in single-object allocation with monetary transfers, rich domains, and non-imposition that low-order strong group incentives already characterize priority rules.

Closest to our negative mechanism is \citet{fengkk24}, who characterized typewise Top Trading Cycles on separable or lexicographic multi-type housing markets. Those rules satisfy strategy-proofness and non-bossiness while failing full group strategy-proofness and cross-type Pareto efficiency. Theorem~\ref{thm:hierarchy} achieves profilewise Pareto efficiency in single-unit assignment on equally spaced grids and arbitrary-order separation by coupling locally group-strategy-proof four-job blocks through one-bit outcome signals prior to a single market-wide Top Trading Cycles clearing step. Building on variable control rights \citep{papai,pyciaunver} and classical fixed-endowment Top Trading Cycles \citep{shapleyscarf,bird,sandholtztai}, our construction identifies when report-dependent temporary endowments preserve all lower-order coalitional incentives while unlocking collusion at a prescribed coalition size.

Finally, our quality--commuting environment connects to symmetric single-peaked voting \citep{masso}, local-to-global incentive equivalence \citep{klausbochet,sato}, single-peaked housing markets with fixed endowments \citep{bade,tamura22}, random assignment across common vertical tiers \citep{zhang}, and pairwise-swap efficiency on single-peaked domains \citep{beynier,mandal25}.

\section{Model and coalitional incentive hierarchy}\label{sec:model}

There is a finite nonempty set $N$ of workers ($|N|=n$) and a finite nonempty set $J$ of jobs ($|J|=m$). A job represents a position type, and multiple seats at the same job are identical. Each job $j\in J$ has a distinct physical location $x_j\in\mathbb R$ and a public quality $q_j\in\mathbb R$ (Section~\ref{sec:no-pe} also permits worker-specific qualities $q_{ij}$ on the sufficient side). Each worker receives one job. An \emph{assignment} is a vector $z=(z_i)_{i\in N}\in J^N$, and $F\subseteq J^N$ denotes a nonempty set of feasible assignments.

In a \emph{capacity market}, every worker is eligible for every job, each job $j\in J$ has a positive integer capacity $c_j$ satisfying $\sum_{j\in J}c_j\ge n$, and $F$ consists of all assignments respecting these upper bounds (zero-capacity jobs are deleted before defining preferences). A \emph{balanced unit-capacity market} is the special case with $m=n$, $c_j=1$ for all $j\in J$, complete eligibility, and $F=\mathrm{Bij}(N,J)$ equal to the set of all bijections from $N$ to $J$.

Each worker $i\in N$ draws an ideal location $t$ from a nonempty interval $I_i\subseteq\mathbb R$ (bounded, unbounded, or a singleton) and evaluates job $j$ by
\begin{equation}
 v_{ij}(t)=q_{ij}-|t-x_j|,\label{eq:utility}
\end{equation}
writing $v_j(t)=q_j-|t-x_j|$ when qualities are common across workers. Every parameter $t\in I_i$ at which any two jobs tie in utility is excluded, and we assume the remaining set of strict parameters is nonempty. Let $D_i$ denote the finite set of strict linear orders over $J$ induced by worker $i$'s strict parameters, and put $D=\prod_{i\in N}D_i$. Truthful preferences and admissible reports share the domain $D$, where parameters inducing the same strict order represent the same report. When $I_i=\mathbb R$, we call $D_i$ the \emph{full-line strict domain}. Write $g\succ_P h$ if ranking $P$ places $g$ strictly above $h$, $g\succeq_P h$ if $g=h$ or $g\succ_P h$, and $U_P(h)=\{g\in J:g\succ_P h\}$ for the strict upper contour set of $h$ at $P$.

A deterministic assignment rule $f:D\to F$ is \emph{strategy-proof} (SP) if $f_i(P)\succeq_{P_i}f_i(Q_i,P_{-i})$ for all $i\in N$, $P\in D$, and $Q_i\in D_i$. It is \emph{physically non-bossy} (NB), in the physical sense of \citet{satterthwaitesonnenschein}, if $f_i(Q_i,P_{-i})=f_i(P)$ implies $f(Q_i,P_{-i})=f(P)$ for all $i\in N$, $P\in D$, and $Q_i\in D_i$. It is \emph{profilewise Pareto efficient} (PE) if at every profile $P\in D$ there is no feasible assignment $z\in F$ such that $z_i\succeq_{P_i}f_i(P)$ for all $i\in N$ and $z_j\succ_{P_j}f_j(P)$ for some $j\in N$.

To measure coalitional deviations consistently, we separate the workers who actually change their submitted reports from truthful coalition members who benefit passively from their colleagues' misreports. For any two profiles $P,Q\in D$, define the set of \emph{actual misreporters} by
\[
 M(P,Q)=\{i\in N:Q_i\ne P_i\}.
\]

\begin{definition}\label{def:coalition}
Fix a deterministic rule $f:D\to F$ and an integer $k\ge 1$.
\begin{enumerate}[label=\textup{(\roman*)},nosep]
\item The rule $f$ is \emph{strongly $k$-mover group strategy-proof} if there do not exist profiles $P,Q\in D$ with $1\le |M(P,Q)|\le k$ and a coalition $C\subseteq N$ (of any size) containing $M(P,Q)$ such that $f_i(Q)\succeq_{P_i}f_i(P)$ for all $i\in C$ and $f_j(Q)\succ_{P_j}f_j(P)$ for some $j\in C$. When $k=n$, $f$ is \emph{strongly group strategy-proof} (strong GSP).
\item The rule $f$ is \emph{weakly $k$-coalition group strategy-proof} if there do not exist profiles $P,Q\in D$ and a coalition $C\subseteq N$ with $1\le |C|\le k$ and $M(P,Q)\subseteq C$ such that $f_i(Q)\succ_{P_i}f_i(P)$ for every $i\in C$. When $k=n$, $f$ is \emph{weakly group strategy-proof} (weak GSP).
\end{enumerate}
\end{definition}

Observe that $f$ is strongly $k$-mover GSP whenever $|M(P,Q)|\le k$ and $f_i(Q)\succeq_{P_i}f_i(P)$ for every actual misreporter $i\in M(P,Q)$ together imply $f(Q)=f(P)$. Indeed, when the complete assignment is unchanged, neither an actual misreporter nor any truthful bystander can gain. Because preferences in $D$ are strict, the first level $k=1$ coincides with our two individual axioms:
\begin{equation}
 \text{SP}+\text{physical NB}\iff\text{strong $1$-mover GSP}.\label{eq:one-mover}
\end{equation}
To verify \eqref{eq:one-mover}, suppose $f$ satisfies SP and NB and let $M(P,Q)=\{i\}$ with $f_i(Q)\succeq_{P_i}f_i(P)$. Strategy-proofness gives $f_i(P)\succeq_{P_i}f_i(Q)$, strictness of $P_i$ forces $f_i(Q)=f_i(P)$, and physical NB yields $f(Q)=f(P)$, ruling out any gain for $i$ or any truthful partner. Conversely, strong $1$-mover GSP implies SP (taking $C=\{i\}$) and physical NB (if $f_i(Q_i,P_{-i})=f_i(P)$ while $f_j(Q_i,P_{-i})\ne f_j(P)$ for some $j\ne i$, taking the endpoint that assigns $j$ the $P_j$-worse job as true produces a breach by $C=\{i,j\}$ with sole mover $i$).

All bounded-mover tests therefore sit on one nested ladder,
\[
 \underbrace{\text{SP}+\text{physical NB}}_{\text{strong $1$-mover GSP}}\;\Longleftarrow\;\text{strong $2$-mover GSP}\;\Longleftarrow\;\cdots\;\Longleftarrow\;\underbrace{\text{strong GSP}}_{\text{strong $n$-mover GSP}},
\]
and strong $k$-mover GSP implies SP and physical NB at every $k\ge 1$. Throughout the paper, unqualified group strategy-proofness refers to strong GSP ($k=n$).

\subsection{Eliminating job-preserving misreporters}\label{subsec:movers}

On an arbitrary restricted domain, strong and weak group strategy-proofness can diverge for a single rule because a manipulation may require helper misreporters who keep their own jobs while altering the assignment of truthful partners \citep[Example~3]{alva}. In our quality--commuting environment, every worker possesses an admissible report that simultaneously minimizes the strict upper contour set of any chosen job. Consequently, for any deterministic SP and physical NB rule, every strong $k$-mover breach reduces to a strict gain by at most $k$ actual misreporters.

\begin{proposition}\label{prop:movers}
Let $F\subseteq J^N$ be any nonempty feasible set and let each worker rank distinct jobs by \eqref{eq:utility} on the strict part of her interval $I_i$. Fix any deterministic SP and physical NB rule $f:D\to F$ and any integer $k\ge 1$. The rule $f$ is strongly $k$-mover GSP if and only if it is weakly $k$-coalition GSP. Specifically, whenever strong $k$-mover GSP fails, there exist profiles $\tilde P,\tilde Q\in D$ with $2\le |M(\tilde P,\tilde Q)|\le k$ such that $f_i(\tilde Q)\succ_{\tilde P_i}f_i(\tilde P)$ for every $i\in M(\tilde P,\tilde Q)$.
\end{proposition}

\begin{proof}
We first record a general \emph{retention principle} that holds for any deterministic SP and physical NB rule on any product domain. Holding $P_{-i}$ fixed, if $f_i(P)=h$ and an admissible report $S\in D_i$ satisfies $U_S(h)\subseteq U_{P_i}(h)$, then $f(S,P_{-i})=f(P)$. Indeed, by SP worker $i$'s attainable menu at $P_{-i}$ contains no job in $U_{P_i}(h)$, so $h$ remains her unique favorite in that menu under $S$, and physical NB preserves the entire assignment.

Next, for every worker $i\in N$ and job $h\in J$, we find an admissible report $T_{i,h}\in D_i$ minimizing $U_R(h)$ by set inclusion across all $R\in D_i$. For any rival job $g\ne h$, the utility difference
\[
 v_{ig}(t)-v_{ih}(t)=q_{ig}-q_{ih}+|t-x_h|-|t-x_g|
\]
is weakly increasing as $t$ moves away from $x_h$ on either side separately. If all strict parameters of worker $i$ lie weakly on one side of $x_h$, the sets $U_R(h)$ form a nested chain under set inclusion across the finite set $D_i$ and therefore attain a minimum. If strict parameters exist on both sides of $x_h$, deleting closed half-line ties leaves an open interval containing $x_h$. No tie involving $h$ can occur at $x_h$ itself, because $|q_{ig}-q_{ih}|=|x_g-x_h|$ would create a closed half-line tie covering one entire side of $x_h$, contradicting admissibility on both sides. Choosing a strict parameter sufficiently close to $x_h$ preserves all strict comparisons with $h$ while avoiding finitely many isolated ties among other jobs, minimizing $U_R(h)$ against all rivals simultaneously.

Now suppose strong $k$-mover GSP fails at $P,Q\in D$ with $1\le |M(P,Q)|\le k$ and coalition $C\supseteq M(P,Q)$, so $f(Q)\ne f(P)$. For each actual misreporter $i\in M(P,Q)$ who receives the same job $h_i=f_i(P)=f_i(Q)$ at both endpoints, replace both $P_i$ and $Q_i$ sequentially by $T_{i,h_i}$. By the retention principle, each replacement preserves both complete assignments $f(P)$ and $f(Q)$. Denote the resulting profiles by $\tilde P,\tilde Q\in D$. Since $f(\tilde Q)=f(Q)\ne f(P)=f(\tilde P)$, the set $M(\tilde P,\tilde Q)$ is nonempty. Every surviving mover $i\in M(\tilde P,\tilde Q)$ belonged to $M(P,Q)\subseteq C$, retains $\tilde P_i=P_i$, weakly prefers $f_i(\tilde Q)$ to $f_i(\tilde P)$, and changes jobs, so strictness gives $f_i(\tilde Q)\succ_{\tilde P_i}f_i(\tilde P)$. Strategy-proofness rules out $|M(\tilde P,\tilde Q)|=1$, giving $2\le |M(\tilde P,\tilde Q)|\le k$. The converse implication is immediate from Definition~\ref{def:coalition}.
\end{proof}

Proposition~\ref{prop:movers} establishes one-point connectedness \citep{alva} directly from the spatial primitives. Notice that replacing job-preserving movers alters their coordinate in the starting profile while leaving both complete assignments untouched.

Three distinct quantifiers govern the theorems that follow and should be kept separate. The first is market-wide safety across all rules: fixing a market, we ask whether every rule in a specified axiom class satisfies strong GSP (Theorems~\ref{thm:primitive} and~\ref{thm:single-midpoint}, and Propositions~\ref{prop:four-breakpoint}--\ref{prop:tiers}). The second is the minimum number of coincidences across layouts of fixed population size $n$: among balanced unit-capacity equal-quality full-line markets without triple or higher coincidences, we find the smallest number of double midpoints for which some layout admits a manipulable deterministic PE, SP, and physical NB rule (Corollary~\ref{cor:two-coincidences}), without claiming that every layout with that many coincidences fails. The third is the minimum mover count for a fixed rule: on a given grid market, we construct an explicit PE, SP, and physical NB rule that satisfies strong $(K-1)$-mover GSP yet fails weak $K$-coalition GSP (Theorem~\ref{thm:hierarchy}).

\section{First-level collapse without efficiency}\label{sec:no-pe}

We begin by characterizing when individual incentives and physical non-bossiness guarantee full group strategy-proofness without imposing Pareto efficiency. The criterion depends directly on primitive job locations, public qualities, and workers' admissible intervals.

\subsection{Simultaneous reversals and the primitive criterion}\label{subsec:primitive}

For two jobs with $x_j<x_k$ and worker $i$'s qualities $q_{ij},q_{ik}$, the utility difference $v_{ij}(t)-v_{ik}(t)$ is constant for $t\le x_j$, strictly decreasing with slope $-2$ on $[x_j,x_k]$, and constant for $t\ge x_k$. Their strict comparison has a \emph{reversal} precisely when $|q_{ij}-q_{ik}|<x_k-x_j$, in which case the unique reversal occurs at the cutpoint
\begin{equation}
 d_{jk}^i=\tfrac{1}{2}(x_j+x_k+q_{ij}-q_{ik}),\label{eq:cut}
\end{equation}
dropping the superscript $i$ when qualities are common across workers. Job $j$ beats $k$ strictly to the left of $d_{jk}^i$, and $k$ beats $j$ strictly to the right. When $|q_{ij}-q_{ik}|>x_k-x_j$, one job strictly dominates the other across the entire line. When $|q_{ij}-q_{ik}|=x_k-x_j$, the two jobs tie along a closed half-line ($[x_k,\infty)$ or $(-\infty,x_j]$) and never reverse their strict order.

Deleting every closed half-line of ties leaves an open interval $(L_i,U_i)$ (possibly unbounded). Intersecting $(L_i,U_i)$ with $I_i$ defines worker $i$'s \emph{effective interval}
\begin{equation}
 I_i^{\mathrm{eff}}=I_i\cap(L_i,U_i),\label{eq:eff-interval}
\end{equation}
and removing the finitely many isolated pairwise ties inside $I_i^{\mathrm{eff}}$ yields worker $i$'s strict parameter set. We say that worker $i$ \emph{crosses a simultaneous reversal} if two distinct unordered pairs of jobs have a reversal at the same cutpoint $d^*$ and $d^*$ lies in the interior of $I_i^{\mathrm{eff}}$ (equivalently, worker $i$ has strict parameters arbitrarily close to $d^*$ on both sides).

\begin{theorem}\label{thm:primitive}
Let workers rank a finite set of distinct job locations by quality less commuting distance \eqref{eq:utility} on nonempty strict domains generated by individual intervals.
\begin{enumerate}[label=\textup{(\roman*)},nosep]
\item If at most one worker crosses a simultaneous reversal, then every deterministic SP and physical NB rule on every nonempty feasible set $F\subseteq J^N$ is strongly group strategy-proof. This conclusion holds even when qualities $q_{ij}$ vary across workers, using each worker's own reversals.
\item In a capacity market with common public qualities, every deterministic SP and physical NB rule is strongly group strategy-proof if and only if at most one worker crosses a simultaneous reversal. Whenever at least two workers cross simultaneous reversals (possibly at different points), some deterministic SP and physical NB rule takes four assignments and admits a deviation in which those two workers misreport and both strictly gain.
\end{enumerate}
\end{theorem}

Theorem~\ref{thm:primitive} requires no enumeration of preference rankings: one computes the genuine cutpoints in \eqref{eq:cut}, collects repeated values, and counts how many workers' effective intervals contain a repeated value in their interior. Increasing positive job capacities never alters this verdict, whereas joint feasibility restrictions in $F$ can block the four-assignment construction.

\begin{proof}[Proof of Theorem~\ref{thm:primitive}\textup{(ii)} \textup{(necessity)}]
Set $A_j=q_j+x_j$ and $B_j=q_j-x_j$. At any genuine reversal between $l$ and $r$ ($x_l<x_r$), the left job evaluates on its descending branch $A_l-t$ and the right job on its ascending branch $B_r+t$. Assume first that all $A_j$ are distinct and all $B_j$ are distinct. Appendix~\ref{app:ties} (Lemma~\ref{lem:ties}) reduces tied intercepts on $I_i^{\mathrm{eff}}$ to this case while preserving every strict ranking and every genuine reversal inside $(L,U)$.

Two distinct pairs reversing at the same point $d^*$ must be disjoint, because sharing a left or right endpoint would equate the opposite intercepts, and no job can sit on both sides of $d^*$. Their common utility values at $d^*$ differ because their $A$-intercepts differ. Denote the higher-utility pair at $d^*$ by $H$ and the lower-utility pair by $L$. At all strict parameters sufficiently close to $d^*$ on either side, both jobs in $H$ strictly beat both jobs in $L$.

Pick two workers $1$ and $2$ who cross simultaneous reversals $d_1^*$ and $d_2^*$ with reversing pairs $(H_1,L_1)$ and $(H_2,L_2)$, and assign each worker $i\in\{1,2\}$ a designated side of $d_i^*$. Offer worker $i$ her reported favorite in $L_i$ whenever her colleague reports on the colleague's designated side, and her reported favorite in $H_i$ whenever her colleague reports on the opposite side. Within either pair, parameters left of $d_i^*$ select the physical left job and parameters right of $d_i^*$ select the physical right job.

We choose the two designated sides so that workers $1$ and $2$ receive distinct jobs in all four side cells. Any job belonging to $(H_1\cup L_1)\cap(H_2\cup L_2)$ has a fixed high-versus-low membership and left-versus-right position for each worker, forbidding at most one of the four designation combinations. Hence a collision-free choice exists whenever at most three jobs are shared. If all four jobs coincide, the two left endpoints are the leftmost two of the four sites and the two right endpoints are the rightmost two. Matching the order of $A$ on the left pair to the order of $B$ on the right pair at a shared reversal under common public qualities forces identical pairings and $H_1=H_2$, so choosing opposite designated sides avoids collisions in both same-pair cells.

Complete each of the four active outcomes to a fixed capacity-feasible assignment for the remaining $n-2$ workers, ignoring their reports. At fixed report of her colleague, each active worker picks her favorite from a fixed two-job menu and switches jobs whenever she crosses $d_i^*$, establishing SP and physical NB globally. Choosing true parameters on the designated sides sufficiently close to $d_1^*,d_2^*$ and jointly misreporting across $d_1^*,d_2^*$ moves both active workers from $L_i$ to $H_i$, strictly improving both.
\end{proof}

Common public qualities are indispensable for necessity in Theorem~\ref{thm:primitive}\textup{(ii)}, even under unit capacities with vacancies. Take two workers with common interval $[4.9,5.1]$ and four one-seat jobs $(a,b,c,d)$ at $(0,4,6,10)$. Give worker~$1$ qualities $(5,3,1,7)$, inducing strict rankings $bdac$ and $dbca$ across $5$ (high pair $bd$, low pair $ac$), and give worker~$2$ qualities $(5,3,3,5)$, inducing $bcad$ and $cbda$ across $5$ (high pair $bc$, low pair $ad$). Both workers cross a double reversal at $5$, yet every SP and physical NB rule is strongly group strategy-proof because every $2\times 2$ assignment table moving both workers from their low pair to their high pair forces a unit-capacity collision (at $a,c,d$, or $b$ across the four possible true-side orientations).

\subsection{Rule-by-rule extension to rectangle rankings}\label{subsec:extension}

As shown in Section~\ref{subsec:literature} on $(0,4,6,9)$, a commuting domain free of simultaneous reversals still violates standard rich-domain conditions. To establish Theorem~\ref{thm:primitive}\textup{(i)} on arbitrary feasible sets $F$, we extend any given SP and physical NB rule one worker at a time to a rich product domain while keeping all outcomes inside the original range of $f$.

Fix a worker $i$ and suppress $i$ in $A_j=q_{ij}+x_j$ and $B_j=q_{ij}-x_j$, so that
\[
 v_j(t)=\min\{A_j-t,\,B_j+t\}.
\]
Assume all $A_j$ are distinct and all $B_j$ are distinct (Appendix~\ref{app:ties}, Lemma~\ref{lem:ties}, reduces intercept ties on $I_i^{\mathrm{eff}}$ to this case). A \emph{rectangle} of jobs is a subset of the form $J\cap\{A\ge a,\,B\ge b\}$, where either lower bound may be omitted. Let $H_P(h)=U_P(h)\cup\{h\}$ denote the weak upper contour set of $h$ under $P$, and define $\mathcal R_i$ to be the set of all strict rankings $P$ of $J$ such that $H_P(h)$ is a rectangle for every $h\in J$. At any commuting parameter $t$, the jobs achieving utility at least $v$ satisfy $A_j\ge v+t$ and $B_j\ge v-t$, so $D_i\subseteq\mathcal R_i$. When qualities are equal across jobs, rectangles reduce to intervals along the location axis and $\mathcal R_i$ coincides with the complete single-peaked domain.

\begin{proposition}\label{prop:extension}
Under the hypotheses of Theorem~\ref{thm:primitive}\textup{(i)}, every deterministic SP and physical NB rule $f:D\to F$ admits a deterministic SP and physical NB extension $\hat f:\prod_{i\in N}\mathcal R_i\to F$ that agrees with $f$ on $D$ and takes values in the range of $f$ \textup{(}with $\mathcal R_i$ defined via Lemma~\ref{lem:ties} when intercepts tie\textup{)}.
\end{proposition}

Proposition~\ref{prop:extension} preserves arbitrary joint feasibility constraints in $F$ because $\hat f$ never introduces outcomes outside the range of $f$. It does not claim to preserve Pareto efficiency at newly added rectangle rankings, which motivates the separate single-peaked completion developed in Section~\ref{sec:single-midpoint}.

To verify that menu-based extension preserves other workers' incentives, fix the reports of $N\setminus\{i\}$ and let $M\subseteq J$ be worker $i$'s attainable menu. Strategy-proofness implies that every report selects its favorite job in $M$, and physical NB attaches a unique complete assignment to each $h\in M$. No attainable menu can contain two jobs ordered identically in both $A$ and $B$, because the dominated job could never be chosen. Thus for each $h\in M$, every left menu rival $b\in M$ ($x_b<x_h$) satisfies $A_b<A_h$ and $B_b>B_h$, while every right menu rival $c\in M$ ($x_c>x_h$) satisfies $A_c>A_h$ and $B_c<B_h$. Across the full real line (excluding finite ties), job $h$ wins menu $M$ on the nonempty open interval $(\ell_M(h),r_M(h))$ around $x_h$, where
\begin{equation}
 \ell_M(h)=\max_{b\in M:\,x_b<x_h}\frac{A_b-B_h}{2},\qquad
 r_M(h)=\min_{c\in M:\,x_c>x_h}\frac{A_h-B_c}{2},\label{eq:bounds}
\end{equation}
setting $\ell_M(h)=-\infty$ or $r_M(h)=+\infty$ when the corresponding side of $M$ is empty.

\begin{lemma}\label{lem:contain}
Let $M,M'\subseteq J$ be two attainable menus for worker $i$ under distinct intercepts, and let $h\in M$. If every strict full-line distance report selecting $h$ from $M$ also selects $h$ from $M'$, then every rectangle ranking in $\mathcal R_i$ selecting $h$ from $M$ also selects $h$ from $M'$.
\end{lemma}

\begin{proof}
Because $h$ wins $M$ on a nonempty open interval, $h$ must belong to $M'$. Taking closures of the winning intervals in \eqref{eq:bounds} yields $\ell_M(h)\ge\ell_{M'}(h)$ and $r_M(h)\le r_{M'}(h)$. Consequently, for every left competitor $b'\in M'$ ($x_{b'}<x_h$) there exists a left competitor $b\in M$ with $(A_b-B_h)/2\ge(A_{b'}-B_h)/2$, giving $A_b\ge A_{b'}$ and $B_b>B_h$. If $P\in\mathcal R_i$ ranks $b'\succ_P h$, the rectangle $H_P(h)$ contains both $b'$ and $h$, so it satisfies the lower bounds $A\ge A_{b'}$ and $B\ge B_h$ and therefore contains $b\ne h$, meaning $h$ cannot win $M$ under $P$. Symmetrically, every right competitor $c'\in M'$ is dominated on $H_P(h)$ by some right competitor $c\in M$.
\end{proof}

Read from worst job to best job, rankings in $\mathcal R_i$ correspond to deletion sequences that at every step remove either the remaining job with smallest $A$ or the remaining job with smallest $B$. Any nonempty target rectangle inside a larger rectangle can be reached by such deletions, because as long as outside jobs remain, some outside job violates a defining bound of the target, placing the coordinate minimum on that coordinate outside the target. Two structural properties of $\mathcal R_i$ follow immediately. First, for any $P,Q\in\mathcal R_i$ and $h,g\in J$ with $g\succeq_P h$, shrinking $J$ to $H_P(h)$, then to $K_g=J\cap\{A\ge A_g,\,B\ge B_g\}\subseteq H_P(h)\cap H_Q(g)$, next deleting $g$ (an admissible coordinate minimum of $K_g$), and completing arbitrarily produces $S\in\mathcal R_i$ satisfying
\begin{equation}
 H_S(h)\subseteq H_P(h)\qquad\text{and}\qquad H_S(g)\subseteq H_Q(g),\label{eq:common}
\end{equation}
including when $g=h$.

Second, any two rankings in $\mathcal R_i$ are connected by a sequence of adjacent swaps reversing each pair at most once: starting from the worst position, move each successive job of the target deletion sequence backward one adjacent swap at a time, noting that because it is already a coordinate minimum among remaining jobs, every job it passes remains removable after it departs.

\begin{proof}[Proof of Proposition~\ref{prop:extension} and Theorem~\ref{thm:primitive}\textup{(i)}]
By Lemma~\ref{lem:ties}, we may assume that all $A$ and $B$ intercepts are distinct. First enlarge each worker's effective interval $I_i^{\mathrm{eff}}$ to $\mathbb R$ one worker at a time. On any fixed report profile of the others, SP and single-crossing of genuine reversals force worker $i$'s assigned job to move weakly rightward with $t$. Copying the complete assignment from the leftmost original report onto all added left-tail reports, and from the rightmost original report onto all added right-tail reports, preserves SP and physical NB for all workers while making every added tail edge everywhere constant.

Next enlarge each worker's full-line domain to $\mathcal R_i$, starting with the unique worker who crosses a simultaneous reversal on $I_i^{\mathrm{eff}}$ (if one exists). Holding others' reports fixed, assign each $P\in\mathcal R_i$ the original full assignment attached to $\arg\max_{h\in M}P$ on $i$'s old menu $M$. Consider any adjacent report edge of another worker $j$. If that edge was everywhere constant before enlarging $i$, identical $i$-menus and labels keep it constant. Otherwise, the edge reverses a single pair $c\succ d$ to $d\succ c$ (any simultaneous reversal of an unextended worker $j$ lay outside $I_j^{\mathrm{eff}}$ in a copied constant tail, while already-extended workers use single-pair adjacent swaps on $\mathcal R_j$), and prior to enlarging $i$ any nonconstant step along this edge switched $j$ from $c$ to $d$.

Take any $P\in\mathcal R_i$ selecting job $h$ with pre-edge assignment $z$. If $z_j\ne c$, every old full-line report of $i$ choosing $h$ before the edge had label $z$ and retained it across the edge. Lemma~\ref{lem:contain} implies that $P$ also selects $h$ after the edge, and its post-edge label is pinned to $z$. Symmetrically, if $P$'s post-edge assignment $w$ satisfies $w_j\ne d$, then $w=z$. Every nonconstant step along $j$'s edge therefore still switches $j$ from $c$ to $d$. Joining any two reports of $j$ by a path reversing each pair at most once yields SP by transitivity and physical NB whenever endpoint jobs coincide. Iterating over all workers proves Proposition~\ref{prop:extension}.

Finally, suppose $\hat f$ admitted a strong GSP breach from $z=\hat f(P)$ to $w=\hat f(Q)\ne z$ on $\prod_{i\in N}\mathcal R_i$. For each mover $i\in M(P,Q)$, we have $w_i\succeq_{P_i}z_i$, so \eqref{eq:common} with $h=z_i$ and $g=w_i$ provides a report $S_i\in\mathcal R_i$ preserving both $z$ and $w$ by the retention principle. Sequential replacement yields identical profiles assigned both $z$ and $w$, a contradiction. This establishes Theorem~\ref{thm:primitive}\textup{(i)}.
\end{proof}

\section{Efficiency protection under a single double cutpoint}\label{sec:single-midpoint}

Without Pareto efficiency, even a single double cutpoint destroys universal one-mover sufficiency as soon as two workers can straddle it. We now show that on balanced one-seat markets where workers have full-line preferences and every job can be a strict top choice, profilewise Pareto efficiency neutralizes a single double cutpoint across populations of arbitrary size, regardless of how many jobs lie inside or outside the four supporting locations.

\subsection{Arbitrary-population protection and two-path proof}\label{subsec:single-proof}

\begin{theorem}\label{thm:single-midpoint}
Consider a balanced unit-capacity market with $n\ge 4$ workers, distinct job locations $x_1<\cdots<x_n$, common public qualities $q_1,\ldots,q_n$ under which every job can be a strict first choice \textup{(}$|q_j-q_k|<|x_j-x_k|$ for all $j\ne k$\textup{)}, and full-line strict domains for all workers. Suppose at most one cutpoint \eqref{eq:cut} is shared by two distinct pairs of jobs, and no cutpoint is shared by three or more pairs. Then every deterministic rule $f:D\to\mathrm{Bij}(N,J)$ that satisfies profilewise PE, SP, and physical NB is strongly group strategy-proof.
\end{theorem}

In particular, on any four-job market ($n=4$) with top-reachable common public qualities and full-line support, at most one cutpoint can be shared by two pairs, so every deterministic PE, SP, and physical NB rule is strongly group strategy-proof.

Rather than attempting to delete jobs or induct on $n$, our proof operates directly on the $n$-worker market. Appendix~\ref{app:single-midpoint} first reduces top-reachable public qualities to equal qualities, localizes any putative manipulation to a two-mover crossed square across the double cutpoint, and extends the rule uniquely to the coupled single-peaked domain while preserving PE, SP, and physical NB. In the main proof below, we select a lexicographically minimal crossed square over all active pairs and bystander profiles, show that single-inversion bystander steps control how interior jobs move between the two collusion corners, and trace two vertex-disjoint directed allocation paths from the inner supporting jobs strictly leftward until both collide at the single left outer supporting job.

\begin{proof}[Proof of Theorem~\ref{thm:single-midpoint}]
If no cutpoint is shared by two pairs, Theorem~\ref{thm:primitive}\textup{(i)} delivers strong GSP without PE. Assume therefore that exactly one cutpoint is shared by two pairs, $a<b<c<d$ with $d_{ad}=d_{bc}$, and all other cutpoints are distinct. By Appendix~\ref{app:single-midpoint} (Proposition~\ref{prop:public-transfer}), a manipulable deterministic PE, SP, and physical NB rule exists under top-reachable common public qualities if and only if one exists under equal qualities with the same market size $n$ and supporting indices $a<b<c<d$. We therefore work under equal qualities and identify jobs with their ordered indices $1<\cdots<n$.

Suppose for contradiction that some deterministic PE, SP, and physical NB rule $f$ violates strong GSP. Let $\mathcal C$ denote the \emph{coupled single-peaked domain}, consisting of all strict single-peaked rankings on $1<\cdots<n$ satisfying $a\succ d\iff b\succ c$. By Appendix~\ref{app:single-midpoint} (Propositions~\ref{prop:localization} and~\ref{prop:completion}), $f$ extends to a deterministic PE, SP, and physical NB rule on $\mathcal C^n$ that preserves original outcomes and admits a \emph{crossed square}: fixing the other $n-2$ workers' reports in $\mathcal C$, two active workers $A$ and $B$ varying across an adjacent critical edge $(L',R')$ of $\mathcal C$ (reversing only $(a,d)$ and $(b,c)$) switch along opposite supporting pairs across the four corners.

Partition the job axis into the supporting hull $H=[a,d]$, left shoulder $S=(a,b)$, center $Z=(b,c)$, right shoulder $T=(c,d)$, and outer set $O=J\setminus H$. Because every prefix of a single-peaked ranking is an interval on the axis, $(b,c)$ and $(a,d)$ each appear consecutively on any critical edge $(L',R')$ of $\mathcal C$: both $L'$ and $R'$ rank all of $Z$ first, then $bc$ (at $L'$) or $cb$ (at $R'$), then $S\cup T$ in a common order, then $ad$ (at $L'$) or $da$ (at $R'$), and finally $O$ in a common order. Fix one native critical edge $(L,R)$ from the original full-line domain. On every critical edge $(L',R')$, the strict upper contour sets of the four supporting jobs coincide with those at $(L,R)$:
\begin{align*}
 U_{L'}(b)&=Z,\qquad U_{L'}(c)=Z\cup\{b\},\qquad U_{L'}(a)=(a,d),\qquad U_{L'}(d)=H\setminus\{d\}, \\
 U_{R'}(c)&=Z,\qquad U_{R'}(b)=Z\cup\{c\},\qquad U_{R'}(d)=(a,d),\qquad U_{R'}(a)=H\setminus\{a\}.
\end{align*}

Relabeling $(A,B)$ if necessary places the outer-pair assignment at corner $(L',R')$, fixing $(A,B)$'s jobs across the four corners as
\[
 U=(L,L)\mapsto(b,a),\;\; X=(L,R)\mapsto(a,d),\;\; Y=(R,L)\mapsto(c,b),\;\; V=(R,R)\mapsto(d,c),
\]
where replacing $(L',R')$ by $(L,R)$ for each active worker preserves all four complete assignments by the retention principle. Write $W_i$ for worker $i$'s job at corner $W\in\{U,X,Y,V\}$, and use equalities between corner symbols to mean equality of complete $n$-worker assignments.

\medskip\noindent\textbf{Step 1: Lexicographic selection and table preservation.}
For any $R_i\in\mathcal C$, call an ordered pair $(p,q)$ with $p<q$ an \emph{inversion} of $R_i$ if $q\succ_{R_i}p$. Over all ordered active pairs $(A,B)$ and all bystander profiles in $\mathcal C^{n-2}$ generating the crossed square above at $(L,R)$, pick one that first minimizes the number of bystanders reporting $d\succ a$, and second minimizes the total number of inversions summed over all bystanders.

Along any single-worker step $R_i\to R'_i$ holding others fixed, changing job from $q$ to $p$ requires $q\succ_{R_i}p$ and $p\succ_{R'_i}q$ by SP (making $q\to p$ the sole possible change when only $(p,q)$ reverses), whereas keeping the same job preserves the entire assignment by physical NB. Along an active edge $L\to R$, a moving active worker switches either $a\to d$ or $b\to c$. Say that a bystander move \emph{preserves the table} if $(A,B)$'s eight corner jobs remain unchanged. Preserving $(A,B)$'s jobs at $(X,Y)$ alone, or at $(U,V)$ alone, forces the whole table to be preserved: on either two-step path between those two corners, a constant active edge would copy one corner's complete assignment and force the second active edge to jump between $\{a,d\}$ and $\{b,c\}$ (impossible), whereas two moving active edges uniquely pin the switching pairs. By lexicographic minimality, no bystander has a legal single step in $\mathcal C$ that eliminates the coupled double inversion or an ordinary single inversion while preserving the table.

\medskip\noindent\textbf{Step 2: No bystander can eliminate the coupled double inversion in one step.}
Suppose bystander $i$ has a legal step in $\mathcal C$ reversing only $(d\succ a,\,c\succ b)$ to $(a\succ d,\,b\succ c)$, denoting post-step corners by primes. At any corner that changes, $i$ switches either $d\to a$ or $c\to b$. At $V$, active workers hold $d$ and $c$, so $V'=V$. Destroying the table therefore requires $U'\ne U$, forcing $U_i\in\{c,d\}$.
\begin{itemize}[leftmargin=1.8em,nosep]
\item If $U_i=c$, then $U'_i=b$. Since $Y_i\notin\{b,c\}$, $Y'_i\ne b$, so $A$'s edge $U'\to Y'$ cannot stay constant or use $(b,c)$ (held by $i$ at $U'$) and switches $A:a\to d$, forcing $Y_i=d$ and $Y'_i=a$. At $B=L$, pair $(i,A)$ on $(R'_i,R_i)\times(L,R)$ forms a crossed square $(U',Y',U,Y)$.
\item If $U_i=d$, then $U'_i=a$. Since $X_i\notin\{a,d\}$, $X'_i\ne a$, so $B$'s edge $U'\to X'$ switches $B:b\to c$, forcing $X_i=c$ and $X'_i=b$. At $A=L$, pair $(B,i)$ forms a crossed square $(U',U,X',X)$.
\end{itemize}
In both cases, $i$ leaves the bystanders and the displaced active worker enters at $L$ ($a\succ d$), reducing the count of bystanders reporting $d\succ a$ against Step~1.

\medskip\noindent\textbf{Step 3: Corner changes under an ordinary single-inversion elimination.}
Consider any bystander $i$ whose job $h=X_i$ lies in $(a,d)$ and satisfies $Y_i\ne h$. At $X$, $A$ holds $a$ with $U_L(a)=(a,d)$ and $B$ holds $d$ with $U_R(d)=(a,d)$, so both active workers prefer $h$ to their own jobs. Profilewise PE at $X$ forces $i$ to prefer $h$ over both $a$ and $d$, and single-peakedness extends $h\succ_i o$ to every outer job $o\in O$.

We first establish an auxiliary profile for $A$. Let $P\in\mathcal C$ rank $H$ in increasing order $a\succ\cdots\succ d$, followed by $L$'s outer tail ($P$ is single-peaked with $a\succ d$ and $b\succ c$). At $(P,R)$, retention from $X=(L,R)$ (where $A$ holds $a$, ranked strictly first under $P$) yields $X$. Switching $B$ from $R$ to $L$ at $A=P$ must also yield $X$: if the assignment changed, $B$ could only move from $d$ to $a$, while $A$'s menu at $B=L$ contains $b$ (from $U=(L,L)$) and would assign $A$ some job in $(a,b]$ under $P$, creating a Pareto-improving swap between $A$ (preferring $a$) and $B$ (preferring $(a,b]$ at $L$). Thus $(P,L)$ outputs $X$.

Now let bystander $i$ execute a legal single step in $\mathcal C$ eliminating an ordinary inversion $(p,q)$ ($p<q$, adjacent in $i$'s ranking). At every changed corner, $i$ switches $q\to p$, and by Step~1 the table cannot survive. Two mutually exclusive cases arise:
\begin{enumerate}[label=\textup{(\arabic*)},nosep]
\item If $X'=X$, then $X_i=p$, $Y_i=q$, and at least one of $U_i,V_i$ equals $q$.
\item If $X'\ne X$, then $X_i=q$, and either $Y_i=p$ (with $Y\in\{U',V'\}$) or else $U'=X'=V'=W$ for a single assignment $W$ satisfying $(W_A,W_B)=(b,c)$ and $U_i=X_i=V_i=q$ (the \emph{$W$-case}). Whenever $X_i\in\{b,c\}$, the $W$-case is impossible and $Y_i=p$.
\end{enumerate}

For (1), suppose $X'=X$. Destroying the table forces $Y'\ne Y$, so $Y_i=q\ne X_i$. If $U'=X$ or $V'=X$, that changed corner assigns $i$ job $p=X_i$, proving (1). Suppose instead $U'\ne X$ and $V'\ne X$. Because $(X'_A,X'_B)=(a,d)$, $B$ must switch $a\to d$ along $U'\to X'$ ($U'_B=a$) and $A$ must switch $a\to d$ along $X'\to V'$ ($V'_A=d$). If $Y'\notin\{U',V'\}$, unit capacity at $a$ and $d$ forces both $U'\to Y'$ and $Y'\to V'$ to use $(b,c)$, preserving the table against Step~1. If $Y'=U'$, then along $Y'\to V'$ worker $B$ starts at $a$ while $V'_A=d$, forcing $Y'=U'=V'$ (and symmetrically if $Y'=V'$). Then $U'=(L,L)$ assigns $A$ job $d$, yet at $(P,L)$ the original assignment was $X$ (where $X_i\ne q$, so $(P,L)$ stays $X$ after $i$'s step), letting $A$ deviate from $L$ to $P$ to gain $a\succ_L d$, violating SP.

For (2), suppose $X'\ne X$, so $X_i=q\ne Y_i$ and $Y'=Y$ ($(Y'_A,Y'_B)=(c,b)$). If $U'=Y$ or $V'=Y$, that changed corner assigns $i$ job $p=Y_i$. Otherwise $U'\ne Y$ and $V'\ne Y$, so $A$ switches $b\to c$ on $U'\to Y'$ ($U'_A=b$) and $B$ switches $b\to c$ on $Y'\to V'$ ($V'_B=c$). Two nonconstant edges on $U'\to X'\to V'$ would use $(a,d)$ and preserve the table, so one edge is constant and unit capacity forces $U'=X'=V'=W$ with $(W_A,W_B)=(b,c)$ and $U_i=X_i=V_i=q$. When $X_i\in\{b,c\}$, $U_A=b$ and $V_B=c$ preclude $U_i=X_i=V_i$, ruling out the $W$-case.

In both (1) and (2), we have $q<d$: in (2) $q=X_i\in(a,d)$, while in (1) $q\succ_i p=X_i\succ_i d$ with $p\in(a,d)$ and $p<q$, so single-peakedness excludes $q\ge d$. Moreover, whenever $X_i=q$, adjacency of $(p,q)$ and $q\succ_i a$ exclude $p<a<q$ by single-peakedness, giving $p\ge a$.

\medskip\noindent\textbf{Step 4: Quotient poset of inversions and directional selection.}
By Appendix~\ref{app:single-midpoint} (Proposition~\ref{prop:completion}), inversion sets of rankings in $\mathcal C$ are the lower sets of the quotient poset $(\mathcal Q,\le_{\mathcal Q})$ obtained from the coordinatewise order $(u,v)\le(u',v')\iff(u\le u'\text{ and }v\le v')$ on pairs $u<v$ by identifying $(a,d)$ with $(b,c)$ and taking the transitive closure. Every maximal element of a worker's inversion set can be eliminated in one legal step in $\mathcal C$, and Step~2 excludes the merged double element from being maximal. Every bystander $i$ in Step~3 satisfies $h=X_i\succ_i a$, so $(a,h)$ belongs to her inversion set and at least one eliminable ordinary inversion exists.

We prove a directional bound: if $a<g<h<d$ and $h\succ_i g$ for a bystander $i$ as in Step~3, then $i$ possesses an eliminable ordinary inversion $(p,q)$ satisfying $p\ge g$ and $q\ge h$. Pick a maximal element $(p,q)$ of $i$'s inversion set above $(g,h)$ in $\mathcal Q$. By Steps~2 and~3, $(p,q)$ is ordinary and satisfies $q<d$. Expand $(g,h)\le_{\mathcal Q}(p,q)$ into a chain of strict coordinatewise steps and merges. Because the strict part $<_{\mathcal Q}$ is acyclic (Appendix~\ref{app:single-midpoint}), the merged element $\{(a,d),(b,c)\}$ appears at most once. If the chain avoids the merged element, coordinatewise transitivity yields $p\ge g$ and $q\ge h$. If it visits the merged element, entry via $(a,d)$ would require $g\le a$ and exit via $(a,d)$ would require $d\le q$, both false. Hence both entry and exit use $(b,c)$, giving $(g,h)\le(b,c)\le(p,q)$ coordinatewise and thus $p\ge g$ and $q\ge h$.

\medskip\noindent\textbf{Step 5: Two vertex-disjoint allocation paths eliminate outcome (1).}
Form a directed graph on $J$ by drawing, for each interior job $g\in(a,d)$ held at $X$ by worker $i$, the directed edge $g\to Y_i$. Every vertex in $(a,d)$ has out-degree $1$, vertices outside $(a,d)$ have out-degree $0$, every vertex in $J$ has in-degree at most $1$ (by unit capacity at $Y$), and $b,c$ have in-degree $0$ (held by $B,A$ at $Y$). Following outgoing edges separately from $b$ and from $c$ until exiting $(a,d)$ produces two completely vertex-disjoint directed paths that terminate at distinct vertices in $J\setminus(a,d)$, since the first repeated or shared vertex would either be $b$ or $c$ with positive in-degree or a vertex in $J$ with in-degree at least $2$ (Figure~\ref{fig:two-paths}).

\begin{figure}[t]
\centering
\begin{tikzpicture}[
  >=Latex,
  job/.style={circle,draw,fill=white,inner sep=1.8pt,minimum size=16pt,font=\small},
  outer/.style={circle,draw,fill=gray!12,inner sep=1.8pt,minimum size=16pt,font=\small}
]
  \node[outer] (a) at (0,0) {$a$};
  \node[job] (p1) at (1.8,0) {$g_1$};
  \node[job] (b) at (3.6,0) {$b$};
  \node[job] (p2) at (5.6,0) {$g_2$};
  \node[job] (c) at (7.6,0) {$c$};
  \node[outer] (d) at (9.6,0) {$d$};

  \draw[thin,gray!50] (-0.7,0) -- (10.3,0);
  \node[left=4pt of a,font=\footnotesize,gray!60!black,align=right] {left\\outer};
  \node[right=4pt of d,font=\footnotesize,gray!60!black,align=left] {right\\outer};

  \draw[->,thick,blue!65!black,bend right=42] (b) to node[above=1pt,font=\scriptsize] {$D$ ($X_D=b$)} (p1);
  \draw[->,thick,blue!65!black,bend right=42] (p1) to node[above=1pt,font=\scriptsize] {$Y_i<X_i$} (a);

  \draw[->,thick,red!65!black,bend left=38] (c) to node[below=1pt,font=\scriptsize] {$X_j=c$} (p2);
  \draw[->,thick,red!65!black,bend left=34] (p2) to node[below=1pt,font=\scriptsize] {disjoint, $a\le Y_k<X_k$} (a);

  \node[font=\footnotesize,red!60!black,align=center] at (0,-1.35) {Unit capacity\\collision at $a$};
  \draw[->,thin,red!60!black,dashed] (0,-0.95) -- (a);
\end{tikzpicture}
\caption{Two vertex-disjoint directed allocation paths in the proof of Theorem~\ref{thm:single-midpoint}. Starting from $b$ and $c$ (in-degree $0$), Steps~5 and~6 force every edge along both paths to move strictly leftward while remaining weakly right of $a$, forcing both disjoint paths to exit $(a,d)$ at the single job $a$.}\label{fig:two-paths}
\end{figure}
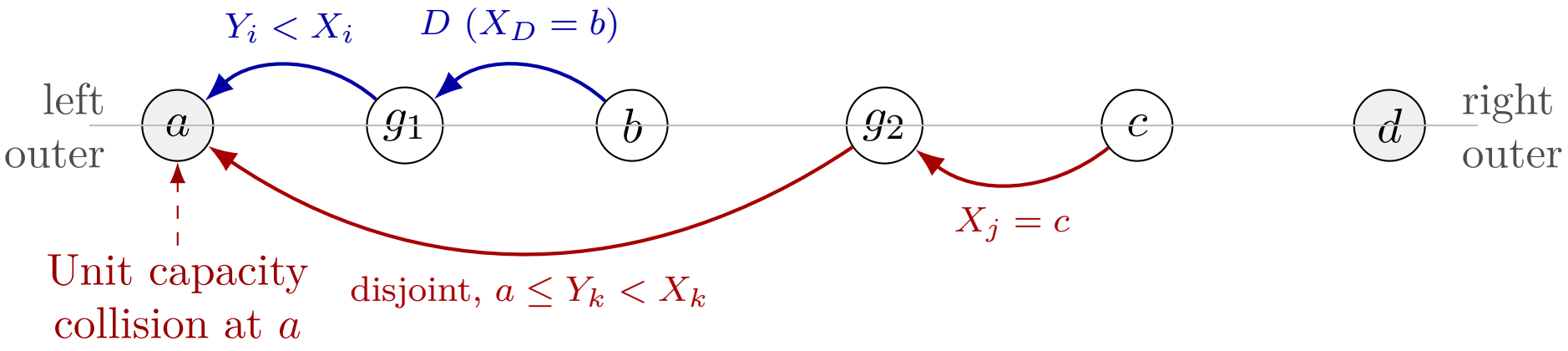

No worker along either path can have an eliminable step in Step~3(1). Suppose worker $i$ on one of the paths had an eliminable step in (1), so $g=X_i<Y_i=h<d$, $h$ immediately precedes $g$ in $i$'s ranking, and $i$ holds $h$ at $U$ or $V$. Let $j\ne i$ hold $h$ at $X$. Unit capacity at $Y$ gives $Y_j\ne h$, PE at $X$ forces $h\succ_j g$ (else $i$ and $j$ swap $g,h$ at $X$), and Step~4 gives $j$ an eliminable ordinary inversion $(p,q)$ with $p\ge g$ and $q\ge h$. If $j$'s step fell in Step~3(2), then $q=X_j=h$, $i\in\{U,V\}\text{-holder of }h$ excludes the $W$-case for $j$, and $Y_j=p<h$ cannot equal $g$ without closing a cycle on the path, forcing $g<p<h$. Single-peakedness of $i$ with $h\succ_i g$ and $h$ adjacent to $g$ forces $p\succ_i h$, whereas $h\succ_j p$, creating a Pareto-improving swap between $i$ (holding $h$) and $j$ (holding $p$) at $Y$. Thus $j$'s step would also fall in Step~3(1) ($h=X_j<Y_j<d$), generating an infinite strictly increasing chain inside $(a,d)$, impossible.

\medskip\noindent\textbf{Step 6: Eliminating the $W$-case and colliding at $a$.}
Let $D$ be the bystander holding $b$ at $X$. By Steps~4--5 and the end of Step~3(2) ($U_A=b$ implies $U_D\ne b$), $D$ has an eliminable step $(p_D,b)$ ($p_D<b$) sending $U$ or $V$ to $Y$. Because $U_D\ne b$ keeps $U'=U\ne Y$, $D$'s step maps $V$ to $Y$.

Suppose another path worker $j$ had an eliminable step $(p_j,q_j)$ producing the $W$-case ($U_j=X_j=V_j=q_j$, mapping $V$ to $W$ with $(W_A,W_B)=(b,c)$). Apply $D$'s step and $j$'s step starting from corner $V$ in both orders:
\begin{itemize}[leftmargin=1.8em,nosep]
\item Applying $D$'s step first maps $V$ to $Y$, where $Y_j\ne X_j=q_j$. Because demoting $q_j$ adjacently below $p_j$ leaves $U(r)$ unchanged for $r\notin\{p_j,q_j\}$ and shrinks $U(p_j)$, we have $U_{R'_j}(Y_j)\subseteq U_{R_j}(Y_j)$, so retention keeps $Y$ after $j$'s step.
\item Applying $j$'s step first maps $V$ to $W$, where $W_A=b$ forces $W_D\ne b$. The identical contour check on $(p_D,b)$ gives $U_{R'_D}(W_D)\subseteq U_{R_D}(W_D)$, keeping $W$ after $D$'s step.
\end{itemize}
Both orders reach the identical report profile, yet $(Y_A,Y_B)=(c,b)\ne(b,c)=(W_A,W_B)$, a contradiction. Every worker $i$ on both paths therefore falls in the first branch of Step~3(2) with $a\le Y_i<X_i$. Both vertex-disjoint paths step strictly leftward inside $[a,d)$ and must both exit $(a,d)$ at $a$, contradicting unit capacity at $a$.
\end{proof}

Because completion to $\mathcal C^n$ requires only that each worker's domain contain at least one maximal chain of $\mathcal C$ generated by a linear extension of $\mathcal Q$ (Appendix~\ref{app:single-midpoint}, Proposition~\ref{prop:chain-equiv}), Theorem~\ref{thm:single-midpoint} extends immediately to heterogeneous maximal-chain domains and to markets with unassigned vacant jobs.

\begin{corollary}\label{cor:heterogeneous}
Under the market primitives of Theorem~\ref{thm:single-midpoint} with a single double cutpoint $d_{ad}=d_{bc}$, let each worker $i$'s domain $D_i\subseteq\mathcal C$ contain at least one maximal chain of $\mathcal C$ \textup{(}stepping from $1\succ\cdots\succ n$ to $n\succ\cdots\succ 1$ one event of $\mathcal Q$ at a time\textup{)}, allowing different domains across workers. Every deterministic PE, SP, and physical NB rule on $\prod_{i\in N}D_i$ is strongly group strategy-proof.
\end{corollary}

\begin{corollary}\label{cor:vacancies}
Let $n\ge 4$ workers be assigned to $m>n$ one-seat jobs with complete eligibility, distinct locations, top-reachable common public qualities, full-line strict domains, and at most one cutpoint shared by two pairs \textup{(}and none by three or more\textup{)}. Every deterministic SP and physical NB rule $f:D\to\mathrm{Inj}(N,J)$ that is profilewise Pareto efficient over all injections \textup{(}including trades into vacant jobs\textup{)} is strongly group strategy-proof.
\end{corollary}

\begin{proof}
Append $m-n$ dummy workers with the same full-line domain $D_i$, and extend $f$ to a balanced rule $\bar f$ on all $m$ workers by assigning original workers via $f$ and letting dummy workers pick sequentially from the remaining jobs in a fixed order. Clearly $\bar f$ inherits SP and physical NB for original workers (identical original assignments leave identical residual job sets) and satisfies SP and physical NB for dummy workers. Any Pareto improvement over $\bar f(P)$ improving an original worker would contradict injection-PE of $f$, while serial dictatorship precludes Pareto improvements among dummy workers alone. Theorem~\ref{thm:single-midpoint} makes $\bar f$ strongly GSP on $m$ workers, ruling out any strong GSP breach of $f$ at fixed dummy reports.
\end{proof}

Notice that injection-PE is essential in Corollary~\ref{cor:vacancies}: unassigned jobs must be genuinely vacant and available for Pareto improvements rather than reserved for unmodeled agents.

\subsection{Sharpness when full-line support or top-reachability is relaxed}\label{subsec:fragility}

Three complementary results show that full-line support and top-reachability in Theorem~\ref{thm:single-midpoint} are both tight, and pinpoint how much preference expressiveness efficiency needs in order to block collusion. Complete proofs appear in Appendix~\ref{app:fragility}.

First, on the equal-quality four-job market $(0,4,6,10)$, restricting all four workers to a narrow common interval $[4.5,5.5]$ around midpoint $5$ leaves only the two strict rankings $1203$ and $2130$ (ranking both inner jobs above both outer jobs), allowing an efficient two-mover manipulation that extends to bounded-support markets of every size $n\ge 4$. Enlarging the common interval just enough to admit one adjacent ranking ($1023$ or $2310$) restores universal strong GSP---even though the outer jobs $0$ and $3$ still never rank first.

\begin{proposition}\label{prop:four-breakpoint}
\leavevmode
\begin{enumerate}[label=\textup{(\roman*)},nosep]
\item On $(0,4,6,10)$ with four equal-quality one-seat jobs, four workers, and a common ideal-point interval $I\subseteq\mathbb R$ inducing strict ranking set $\mathcal R(I)$, every deterministic PE, SP, and physical NB rule is strongly group strategy-proof if and only if $\mathcal R(I)\ne\{1203,2130\}$. When $\mathcal R(I)=\{1203,2130\}$, some deterministic PE, SP, and physical NB rule admits a two-mover deviation in which both misreporters strictly gain.
\item For every $n\ge 4$, there exists an $n$-worker, $n$-job balanced unit-capacity equal-quality market with a common bounded ideal-point interval admitting a deterministic PE, SP, and physical NB rule that fails weak $2$-coalition GSP.
\end{enumerate}
\end{proposition}

Second, even when $n-1$ workers retain full-line preferences, restricting a single worker's interval to the two rankings straddling a coincident cutpoint breaks efficiency protection on every balanced top-reachable layout possessing a coincidence. By contrast, restricting intervals to any bounded window that still contains every cutpoint in its interior preserves the full-line strict ranking set and therefore leaves the market's full-line safety guarantee intact.

\begin{proposition}\label{prop:one-restricted}
Fix any $n\ge 4$ distinct job locations $x_1<\cdots<x_n$ and top-reachable common public qualities \textup{(}$|q_j-q_k|<|x_j-x_k|$ for all $j\ne k$\textup{)} in a balanced unit-capacity market. Every deterministic PE, SP, and physical NB rule remains strongly group strategy-proof under every choice of one worker $D\in N$ and every nonempty interval $I_D\subseteq\mathbb R$ generating at least one strict ranking \textup{(}with the other $n-1$ workers retaining full-line support $\mathbb R$\textup{)} if and only if no cutpoint \eqref{eq:cut} is shared by two distinct pairs of jobs.
\end{proposition}

Third, public quality gaps can violate top-reachability by permanently separating jobs into commonly agreed vertical tiers. Suppose $n\ge 1$ workers face a capacity market ($\sum_{j\in J}c_j\ge n$, $c_j\ge 1$) with common public qualities and individual intervals $I_i\subseteq\mathbb R$ whose effective intervals $I_i^{\mathrm{eff}}=I_i\cap(L,U)$ generate nonempty strict domains $D_i$. Assume $J$ partitions into ordered tiers $S_1,\ldots,S_r$, each containing at most two distinct jobs (possibly with multiple seats), such that every admissible ranking places all of $S_s$ strictly above all of $S_{s'}$ whenever $s<s'$. With tier capacity $C_s=\sum_{j\in S_s}c_j$, every Pareto-efficient assignment seats
\[
 m_s=\min\!\left\{C_s,\ \max\!\left\{0,\ n-\sum_{u<s}C_u\right\}\right\}
\]
workers in tier $S_s$. Call $(H_i,L_i)$ an \emph{active double selection} for worker $i$ if $H_i$ and $L_i$ are two-job tiers with $H_i$ above $L_i$, $m_{H_i},m_{L_i}>0$, and their two within-tier comparisons reverse genuinely at the same cutpoint in the interior of $I_i^{\mathrm{eff}}$. Two active double selections $(H_i,L_i)$ and $(H_k,L_k)$ for distinct workers $i\ne k$ are \emph{seat-feasible} if $\#\{\ell\in\{i,k\}:s\in\{H_\ell,L_\ell\}\}\le m_s$ for every tier $s$.

\begin{proposition}\label{prop:tiers}
In any capacity market partitioned into common vertical tiers of size at most two as above, every deterministic PE, SP, and physical NB rule is strongly group strategy-proof if and only if no seat-feasible pair of active double selections exists. Whenever a seat-feasible pair exists, some deterministic PE, SP, and physical NB rule admits a two-mover deviation in which both selected workers strictly gain.
\end{proposition}

\begin{example}\label{ex:tiers}
Place four one-seat jobs at $(0,4,6,10)$ with four full-line workers and common public qualities $(s,10,10,0)$ for $|s|<1$. Both inner jobs dominate both outer jobs everywhere, creating two two-job tiers with efficient occupancies $m_1=m_2=2$. The high tier reverses at $5$ and the low tier reverses at $5+s/2$, so Proposition~\ref{prop:tiers} implies that a manipulable deterministic PE, SP, and physical NB rule exists if and only if $s=0$.
\end{example}

\section{Coalition-size hierarchy on equally spaced grids}\label{sec:hierarchy}

Theorem~\ref{thm:single-midpoint} shows that Pareto efficiency neutralizes a single local double cutpoint across markets of any size. We now establish that efficiency protection fails once multiple symmetric blocks coexist on equally spaced grids $G_n=(0,1,\ldots,n-1)$ for $n\ge 8$, and that no fixed $k$-mover test can certify group strategy-proofness as $n$ grows.

\begin{theorem}\label{thm:hierarchy}
Let $G_n=(0,1,\ldots,n-1)$ be the balanced unit-capacity complete-eligibility market with full-line strict distance domains. For every integer $K\ge 2$ and every integer $n\ge 4K$, there exists an explicit deterministic rule $F_{K,n}:D\to\mathrm{Bij}(N,J)$ satisfying profilewise PE, SP, and physical NB such that:
\begin{enumerate}[label=\textup{(\roman*)},nosep]
\item Whenever $P,Q\in D$ satisfy $|M(P,Q)|\le K-1$ and $F_{K,n,i}(Q)\succeq_{P_i}F_{K,n,i}(P)$ for every actual misreporter $i\in M(P,Q)$, the entire assignment is unchanged: $F_{K,n}(Q)=F_{K,n}(P)$. In particular, $F_{K,n}$ is strongly $(K-1)$-mover group strategy-proof.
\item There exist profiles $P^*,Q^*\in D$ with $|M(P^*,Q^*)|=K$ such that $F_{K,n,i}(Q^*)\succ_{P^*_i}F_{K,n,i}(P^*)$ for every $i\in M(P^*,Q^*)$.
\end{enumerate}
Moreover, for every $K\ge 2$, every $n\ge 4K$, and every $\delta>0$, there exist pairwise distinct, top-reachable common public qualities $q=(q_0,\ldots,q_{n-1})\in\mathbb R^n$ satisfying $\max_j q_j-\min_j q_j<\delta$ and an explicit deterministic PE, SP, and physical NB rule on $(G_n,q)$ satisfying \textup{(i)} and \textup{(ii)}.
\end{theorem}

Choosing $K=\lfloor n/4\rfloor$ shows that on $G_n$ ($n\ge 8$), any uniform mover-count test certifying strong group strategy-proofness across all deterministic PE, SP, and physical NB rules must inspect coalitions of at least $\lfloor n/4\rfloor$ movers. Notice that the distinct-quality assertion in Theorem~\ref{thm:hierarchy} is existential: generic perturbations such as $q_j=\varepsilon j$ with small irrational $\varepsilon$ separate every pair's cutpoint and restore one-mover sufficiency via Theorem~\ref{thm:primitive}\textup{(i)}.

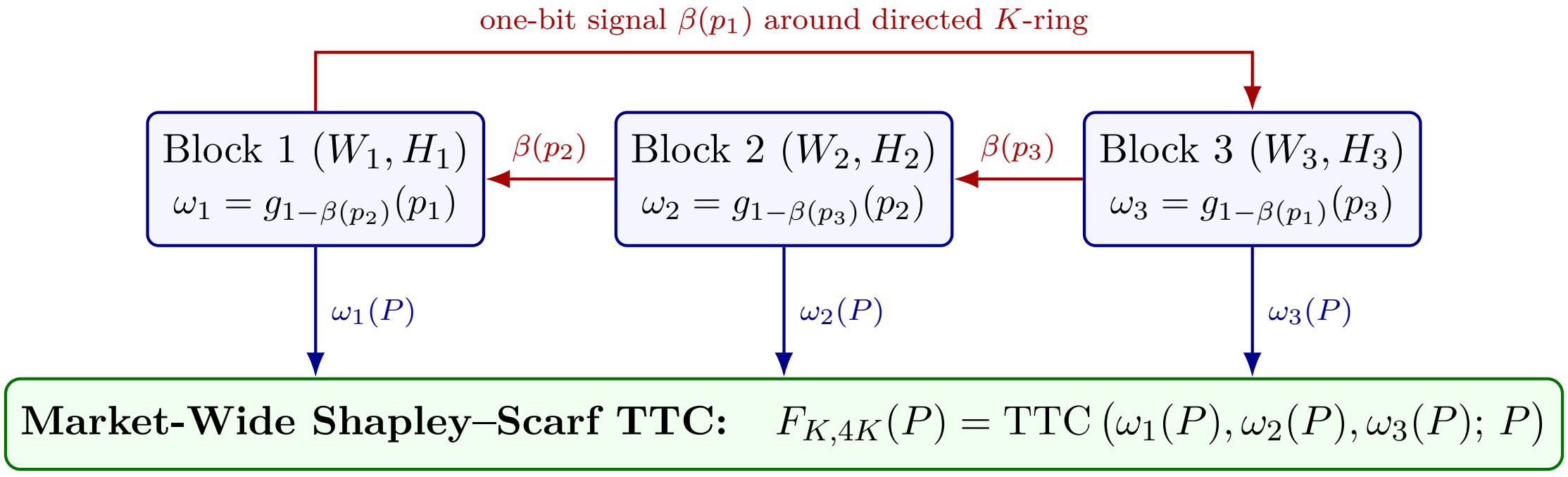
\begin{figure}[t]
\centering
\begin{tikzpicture}[
  >=Latex,
  blk/.style={rectangle,rounded corners=3pt,draw=blue!55!black,fill=blue!4,thick,minimum width=3.1cm,minimum height=1.25cm,align=center,font=\small},
  ttc/.style={rectangle,rounded corners=4pt,draw=green!45!black,fill=green!6,thick,minimum width=9.6cm,minimum height=0.85cm,align=center,font=\small\bfseries}
]
  \node[blk] (b1) at (0,2.3) {Block 1 ($W_1, H_1$)\\{\footnotesize $\omega_1=g_{1-\beta(p_2)}(p_1)$}};
  \node[blk] (b2) at (4.4,2.3) {Block 2 ($W_2, H_2$)\\{\footnotesize $\omega_2=g_{1-\beta(p_3)}(p_2)$}};
  \node[blk] (b3) at (8.8,2.3) {Block 3 ($W_3, H_3$)\\{\footnotesize $\omega_3=g_{1-\beta(p_1)}(p_3)$}};

  \draw[->,thick,red!65!black] (b2.west) -- node[above,font=\scriptsize] {$\beta(p_2)$} (b1.east);
  \draw[->,thick,red!65!black] (b3.west) -- node[above,font=\scriptsize] {$\beta(p_3)$} (b2.east);
  \draw[->,thick,red!65!black] (b1.north) -- ++(0,0.55) -| node[pos=0.25,above,font=\scriptsize] {one-bit signal $\beta(p_1)$ around directed $K$-ring} (b3.north);

  \node[ttc] (ttc) at (4.4,0) {Market-Wide Shapley--Scarf TTC:\quad $F_{K,4K}(P)=\TTC\big(\omega_1(P),\omega_2(P),\omega_3(P);\,P\big)$};

  \draw[->,thick,blue!55!black] (b1.south) -- node[right,font=\scriptsize] {$\omega_1(P)$} (ttc.north -| b1.south);
  \draw[->,thick,blue!55!black] (b2.south) -- node[right,font=\scriptsize] {$\omega_2(P)$} (ttc.north -| b2.south);
  \draw[->,thick,blue!55!black] (b3.south) -- node[right,font=\scriptsize] {$\omega_3(P)$} (ttc.north -| b3.south);
\end{tikzpicture}
\caption{Directed-ring endowment coupling and market-wide TTC clearing for $K=3$ ($G_{12}$). Block $r+1$'s one-bit outcome signal $\beta$ selects whether $g_0$ or $g_1$ generates temporary endowments in block $r$. Under any weak-gain deviation by at most $K-1$ misreporters, eliminating job-preserving movers leaves at least one block untouched and locks $\omega$ backward around the ring.}\label{fig:ring}
\end{figure}

Figure~\ref{fig:ring} illustrates the architecture of $F_{K,4K}$. Partition the $4K$ jobs and $4K$ workers into $K$ contiguous four-job blocks $H_1,\ldots,H_K$ and four-worker groups $W_1,\ldots,W_K$. Within each block, two local endowment rules $g_0$ and $g_1$ depend solely on the three active workers' restricted rankings over their own four-job block and share a one-bit non-bossy outcome invariant $\beta$. Around a directed $K$-ring, block $r+1$'s signal selects which of $g_0,g_1$ generates temporary endowments $\omega_r$ in block $r$, after which a single market-wide Shapley--Scarf Top Trading Cycles (TTC) step produces $F_{K,4K}(P)=\TTC(\omega(P),P)$. Under any deviation by at most $K-1$ misreporters in which no misreporter loses, removing job-preserving movers leaves some block untouched, locking every block's endowment backward around the ring via Lemma~\ref{lem:loss} and reducing invariance to fixed-endowment TTC.

At our benchmark manipulation profile---where the second and third active workers in every block report types $1$ and $3$---having the first active worker $w_0$ in block $r$ cross her block's central cutpoint ($2\to 3$) creates a three-part incentive loop around the ring. First, her own misreport flips her block's signal $\beta$ from $0$ to $1$, which alters block $r-1$'s endowment rule while strictly hurting herself if block $r+1$ stays truthful. Second, her own gain must instead come from block $r+1$'s mover flipping block $r+1$'s signal, switching block $r$ from outer-job rule $g_1$ to inner-job rule $g_0$. Third, only when all $K$ designated movers deviate simultaneously do all $K$ signals flip together, switching every block to $g_0$ while market-wide TTC executes zero trades.

\subsection{Local four-job rules and shared outcome signal}\label{subsec:local-blocks}

Theorem~\ref{thm:single-midpoint} at $n=4$ guarantees that on a balanced four-job full-line market with top-reachable common public qualities, no single four-job block admits a manipulable deterministic PE, SP, and physical NB rule in isolation. Our construction therefore designs two local endowment rules $g_0,g_1$ meeting three properties simultaneously. First, each local rule in isolation is efficient, SP, physical NB, and hence strongly group strategy-proof by Theorem~\ref{thm:single-midpoint}. Second, both rules induce the identical one-bit signal $\beta$ computed solely from the realized block endowment, so physical NB prevents any worker from flipping $\beta$ without changing her own endowment. Third, at $(r_1,r_2)=(1,3)$, as $w_0$ crosses the central cutpoint ($2\to 3$), both rules flip $\beta$ from $0$ to $1$ while $g_0$ assigns $w_0$ an inner job and $g_1$ assigns her an outer job.

Consider one four-job block $H=\{0,1,2,3\}$ with four workers $\{w_0,w_1,w_2,w_3\}$ and the six-ranking domain $\mathcal D_4=\{0,1,2,3,4,5\}$ induced by a single double cutpoint:
\[
 0:0123,\quad 1:1023,\quad 2:1203,\quad 3:2130,\quad 4:2310,\quad 5:3210.
\]
Call $w_0,w_1,w_2$ the \emph{active workers} and $w_3$ the \emph{passive receiver}. A local rule $g:\mathcal D_4^3\to\mathrm{Bij}(\{0,1,2,3\},H)$ depends only on $(r_0,r_1,r_2)$ and assigns the residual job to $w_3$. Say that $g$ satisfies \emph{3-worker injection-PE} if at every $r\in\mathcal D_4^3$, every active worker strictly prefers her assigned job to $g_{w_3}(r)$ and no two active workers can profitably swap jobs. For any permutation $(i_1,i_2,i_3)$ of $(0,1,2)$, let $\SD(i_1,i_2,i_3)(r)$ assign $H$ sequentially to $w_{i_1},w_{i_2},w_{i_3}$ according to their reported favorites among remaining jobs, leaving the last job to $w_3$.

\begin{definition}\label{def:g0g1}
For any $(r_0,r_1,r_2)\in\mathcal D_4^3$ \textup{(}ignoring $r_3$\textup{)}, define $g_0$ and $g_1$ as follows:
\begin{enumerate}[label=\textup{(\roman*)},nosep]
\item Under $g_0$, output $\SD(0,2,1)(r)$ if $r_0=5$ and $r_2\in\{3,4,5\}$, and output $\SD(0,1,2)(r)$ otherwise.
\item Under $g_1$, partition $\mathcal D_4^3$ into five mutually exclusive branches:
  \begin{itemize}[leftmargin=1.5em,nosep]
  \item \textup{B1:} $(r_0,r_1,r_2)\in\{1,2,3\}\times\{1,2,3\}\times\{3,4\}\implies\SD(2,1,0)(r)$,
  \item \textup{B2:} $(r_0,r_1,r_2)\in\{3,4\}\times\{4,5\}\times\{3,4,5\}\implies\SD(0,1,2)(r)$,
  \item \textup{B3:} $(r_0,r_1,r_2)\in\{5\}\times\{1,2\}\times\{1,2\}\implies\SD(0,1,2)(r)$,
  \item \textup{B4:} $(r_0,r_1,r_2)\in\{5\}\times\{1,2,3,4,5\}\times\{5\}\implies\SD(0,2,1)(r)$,
  \item \textup{B0} \textup{(all remaining triples):} $\SD(2,0,1)(r)$.
  \end{itemize}
\end{enumerate}
\end{definition}

Define the one-bit assignment indicator $\tilde\beta:\mathrm{Bij}(\{0,1,2,3\},H)\to\{0,1\}$ by
\[
 \tilde\beta(\sigma)=\mathbf 1\big[\sigma\in\{(2,1,3,0),(3,1,2,0)\}\big],
\]
where $\sigma=(\sigma(w_0),\sigma(w_1),\sigma(w_2),\sigma(w_3))$. Write $[u,v]$ for integer intervals $\{u,\ldots,v\}$.

\begin{lemma}\label{lem:local-blocks}
Rules $g_0$ and $g_1$ satisfy:
\begin{enumerate}[label=\textup{(\roman*)},nosep]
\item Both $g_0$ and $g_1$ satisfy 3-worker injection-PE, SP, and physical NB on $\mathcal D_4^3$, and when extended trivially to $\mathcal D_4^4$ \textup{(}ignoring $r_3$\textup{)} both satisfy 4-worker PE, SP, physical NB, and strong group strategy-proofness.
\item For every $r=(r_0,r_1,r_2)\in\mathcal D_4^3$, $\tilde\beta(g_0(r))=\tilde\beta(g_1(r))=:\beta(r)$, with $\beta(r)=1$ if and only if $r$ belongs to
\[
 \big(\{3,4\}\times[1,3]\times[3,5]\big)\;\sqcup\;\big(\{5\}\times\{1,2\}\times[2,5]\big)\;\sqcup\;\big(\{5\}\times[3,5]\times[3,5]\big).
\]
\item At $(r_1,r_2)=(1,3)$, switching $r_0$ from $2$ to $3$ flips $\beta$ from $0$ to $1$ and moves $w_0$ from $1$ to $2$ under $g_0$ \textup{(}$g_0(2,1,3)=(1,0,2,3)$, $g_0(3,1,3)=(2,1,3,0)$\textup{)} and from $0$ to $3$ under $g_1$ \textup{(}$g_1(2,1,3)=(0,1,2,3)$, $g_1(3,1,3)=(3,1,2,0)$\textup{)}.
\end{enumerate}
\end{lemma}

Every branch of $g_0$ and $g_1$ executes an active serial dictatorship, delivering 3-worker injection-PE immediately (and hence 4-worker PE, since $w_3$ has in-degree $0$ in any envy graph and single-peakedness precludes a three-worker cycle without a pairwise swap). Strategy-proofness, physical NB, and $\tilde\beta(g_0)=\tilde\beta(g_1)$ are verified across all branch boundaries in Appendix~\ref{subsec:g0g1-verify}, after which Theorem~\ref{thm:single-midpoint} at $n=4$ yields 4-worker strong GSP without circularity.

\subsection{Direction condition and direct loss under a fixed local rule}\label{subsec:loss}

Return to $4K$ workers partitioned into $K\ge 2$ groups $W_1,\ldots,W_K$ paired with disjoint four-job blocks $H_1,\ldots,H_K$, ordered along the axis so that every job in $H_r$ lies left of every job in $H_{r'}$ whenever $r<r'$. For each complete ranking $R\in D_i$, let $\pi_r(R)\in\mathcal D_4$ denote its restriction to $H_r$ (assuming surjectivity onto $\mathcal D_4$), and say $h\in H_r$ is \emph{not block-worst} at $R$ if some job in $H_r$ ranks below $h$ under $R$. Local endowments and market-wide TTC interact through one geometric interface condition: for every block $H_r$, admissible ranking $R$, job $h\in H_r$ not block-worst at $R$, and outside job $z\notin H_r$,
\begin{equation}
 z\succ_R h\implies \pi_r(R)=0\text{ (if $z<H_r$) or }\pi_r(R)=5\text{ (if $z>H_r$)}.\label{eq:dir-D}
\end{equation}
Condition~\eqref{eq:dir-D} allows outside jobs to beat a worker's block-worst job freely and imposes no separation among cutpoints involving outside jobs.

Index the four workers of $W_r$ as $(w_{r,0},w_{r,1},w_{r,2},w_{r,3})$, and write $p_r=(\pi_r(P_{r,j}))_{j=0,1,2}\in\mathcal D_4^3$ for the active-worker block-$r$ projection triple at $P\in D$ (omitting the passive receiver $w_{r,3}$, on whom $g_0,g_1$ and $\beta$ do not depend). Define temporary endowments $\omega(P)=(\omega_1(P),\ldots,\omega_K(P))\in\mathrm{Bij}(N,J)$ cyclically (with block indices modulo $K$) and the final market assignment by
\begin{align}
 \omega_r(P)&=g_{1-\beta(p_{r+1})}(p_r),\qquad r=1,\ldots,K,\label{eq:ring-endow}\\
 F_{K,4K}(P)&=\TTC\big(\omega(P),P\big).\label{eq:ring-ttc}
\end{align}
Because $g_0$ and $g_1$ satisfy 3-worker injection-PE, no active worker ever holds her block-worst job in $\omega(P)$, and no nontrivial TTC trading cycle can remain entirely inside a single block $W_r$.

To translate a local endowment change under a fixed local rule into a post-TTC loss, we establish a purely local property on $\mathcal D_4^3$, proved in Appendix~\ref{subsec:no-escape-proof}.

\begin{lemma}\label{lem:no-escape}
Let $g:\mathcal D_4^3\to\mathrm{Bij}(\{0,1,2,3\},H)$ be any deterministic rule satisfying 3-worker injection-PE, SP, and physical NB. Whenever $p,q\in\mathcal D_4^3$ satisfy $g(p)\ne g(q)$, there exists an active misreporter $w\in\{w_0,w_1,w_2\}$ \textup{(}$p_w\ne q_w$\textup{)} whose endowments $a=g_w(p)$ and $b=g_w(q)$ satisfy $a\succ_{p_w}b$ and have the following no-escape property: for every $z\in H$ with $z\succ_{p_w}a$ and $z\succ_{q_w}b$, no directed envy path in $q$ of length at least $0$ starting at $z$ \textup{(}stepping from each job $j\in H$ to a job $j'\in H$ strictly preferred to $j$ by $j$'s holder under $g(q)$\textup{)} reaches either $g_{w_3}(q)$ or the job of any active worker $e\ne w$ with extreme report $q_e\in\{0,5\}$.
\end{lemma}

Combining Lemma~\ref{lem:no-escape} with Condition~\eqref{eq:dir-D} handles single-worker SP, physical NB, and multi-mover ring locking in one step.

\begin{lemma}\label{lem:loss}
Suppose Condition~\eqref{eq:dir-D} holds, and let $P,Q\in D$ be two profiles at which block $W_r$ runs the same local rule \textup{(}$\beta(p_{r+1})=\beta(q_{r+1})$\textup{)} yet $\omega_r(P)\ne\omega_r(Q)$. Let $w\in W_r$ be the active misreporter selected by Lemma~\ref{lem:no-escape} for $(p_r,q_r)$, with $a=\omega_w(P)$ and $b=\omega_w(Q)$. Then:
\begin{enumerate}[label=\textup{(\roman*)},nosep]
\item $F_{K,4K,w}(P)\succeq_{P_w}a\succeq_{P_w}F_{K,4K,w}(Q)$, so worker $w$ cannot strictly gain from $P$ to $Q$.
\item If $w$ is the only active worker in $W_r$ whose block projection changes \textup{(}$q_{r,-w}=p_{r,-w}$\textup{)}, then $F_{K,4K,w}(P)\succeq_{P_w}a\succ_{P_w}F_{K,4K,w}(Q)$, so worker $w$ strictly loses.
\end{enumerate}
\end{lemma}

\begin{proof}
Individual rationality of TTC at $P$ gives $F_{K,4K,w}(P)\succeq_{P_w}a$. Suppose for contradiction that $z:=F_{K,4K,w}(Q)\succ_{P_w}a$. Since $a\succ_{P_w}b$, we have $z\ne b$, and individual rationality of TTC at $Q$ gives $z\succ_{Q_w}b$.

If $z\notin H_r$, recall that 3-worker injection-PE ensures $a=\omega_w(P)$ is not block-worst at $P_w$ and $b=\omega_w(Q)$ is not block-worst at $Q_w$. Applying Condition~\eqref{eq:dir-D} to $z\succ_{P_w}a$ and $z\succ_{Q_w}b$ forces $\pi_r(P_w)=\pi_r(Q_w)\in\{0,5\}$ depending on whether $z$ sits left or right of $H_r$, contradicting $\pi_r(P_w)\ne\pi_r(Q_w)$.

Hence $z\in H_r$. Follow the nontrivial TTC cycle in which $w$ trades at profile $Q$, starting from $w\to z$. Because 3-worker injection-PE prevents a strict trading cycle from staying inside $H_r$, let $u$ be the first worker encountered along this cycle after $w$ who either is the passive receiver $w_{r,3}$, or is an active worker $u\ne w$ with extreme projection $\pi_r(Q_u)\in\{0,5\}$, or points to an outside job $z'\notin H_r$. The first two possibilities immediately produce a directed envy path inside $H_r$ from $z$ to $w_{r,3}$'s residual job or to an extreme active worker, contradicting Lemma~\ref{lem:no-escape}. In the third possibility, $u\ne w$ (since $w$ pointed to $z\in H_r$) is an active worker whose endowment $\omega_u(Q)$ is not block-worst at $Q_u$ yet loses to $z'\notin H_r$, so Condition~\eqref{eq:dir-D} forces $\pi_r(Q_u)\in\{0,5\}$, again reaching an extreme active worker and contradicting Lemma~\ref{lem:no-escape}. Thus $a\succeq_{P_w}F_{K,4K,w}(Q)$, proving~(i).

When $w$ is the sole active worker in $W_r$ changing block projection, SP of the fixed local rule gives $b\succ_{Q_w}a$, so TTC individual rationality at $Q$ excludes $F_{K,4K,w}(Q)=a$, strengthening~(i) to $a\succ_{P_w}F_{K,4K,w}(Q)$ and proving~(ii).
\end{proof}

\subsection{Ring induction and distinct public qualities}\label{subsec:hierarchy-proof}

Fixed-endowment Shapley--Scarf TTC is profilewise PE, individually rational, SP, physical NB, and strongly group invariant under weak misreporter gains \citep{shapleyscarf,bird,sandholtztai}, with a self-contained proof in Appendix~\ref{subsec:ttc-proof} (Lemma~\ref{lem:ttc}).

\begin{proof}[Proof of Theorem~\ref{thm:hierarchy}]
\noindent\textbf{Step 1: Axioms and $(K-1)$-mover invariance on $4K$ workers under Condition~\eqref{eq:dir-D}.}
Fix $K\ge 2$ and any top-reachable $4K$-job layout partitioned into contiguous ordered blocks $H_1,\ldots,H_K$ satisfying Condition~\eqref{eq:dir-D} and surjecting onto $\mathcal D_4$. Define $F_{K,4K}$ by \eqref{eq:ring-endow}--\eqref{eq:ring-ttc}. Profilewise PE holds at every profile because TTC outputs a Pareto-efficient assignment.

For SP and physical NB, take a unilateral deviation by worker $i\in W_r$ from $P$ to $Q=(Q_i,P_{-i})$. Because $K\ge 2$, block $W_{r+1}$ is unchanged, fixing $W_r$'s local rule. If $\omega_i(Q)=\omega_i(P)$, physical NB of the local rule preserves $\omega_r(Q)=\omega_r(P)$, Lemma~\ref{lem:local-blocks}\textup{(ii)} preserves $\beta(q_r)=\beta(p_r)$ and hence $\omega(Q)=\omega(P)$ globally, and fixed-endowment TTC yields SP and physical NB. If $\omega_i(Q)\ne\omega_i(P)$, worker $i$ is active and is the sole active worker in $W_r$ changing block projection, so Lemma~\ref{lem:loss}\textup{(ii)} gives $F_{K,4K,i}(P)\succ_{P_i}F_{K,4K,i}(Q)$ (verifying SP and making NB vacuous).

For strong $(K-1)$-mover invariance, suppose $|M(P,Q)|\le K-1$ and $F_{K,4K,i}(Q)\succeq_{P_i}F_{K,4K,i}(P)$ for all $i\in M(P,Q)$, yet $F_{K,4K}(Q)\ne F_{K,4K}(P)$. For each mover $i\in M(P,Q)$ keeping $h_i=F_{K,4K,i}(P)=F_{K,4K,i}(Q)$, sequentially replace both $P_i$ and $Q_i$ by an admissible report ranking $h_i$ strictly first (using top-reachability). By SP and physical NB, each replacement keeps both complete assignments unchanged, leaving profiles $\tilde P,\tilde Q$ with $1\le |M(\tilde P,\tilde Q)|\le K-1$ and $F_{K,4K,i}(\tilde Q)\succ_{\tilde P_i}F_{K,4K,i}(\tilde P)$ for all $i\in M(\tilde P,\tilde Q)$.

Because there are $K$ disjoint blocks and at most $K-1$ surviving movers, some block $W_{r_0}$ contains no member of $M(\tilde P,\tilde Q)$, giving $\beta(\tilde p_{r_0})=\beta(\tilde q_{r_0})$. Step backward around the ring: whenever $\beta(\tilde p_{r+1})=\beta(\tilde q_{r+1})$, block $W_r$ runs the same local rule at $\tilde P$ and $\tilde Q$. Having $\omega_r(\tilde P)\ne\omega_r(\tilde Q)$ would yield a mover in $W_r\cap M(\tilde P,\tilde Q)$ who fails to strictly gain by Lemma~\ref{lem:loss}\textup{(i)}, a contradiction. Thus $\omega_r(\tilde Q)=\omega_r(\tilde P)$ and $\beta(\tilde q_r)=\beta(\tilde p_r)$. Completing all $K$ steps gives $\omega(\tilde Q)=\omega(\tilde P)$, and Lemma~\ref{lem:ttc} forces $F_{K,4K}(\tilde Q)=F_{K,4K}(\tilde P)$, a contradiction.

\medskip\noindent\textbf{Step 2: Condition~\eqref{eq:dir-D} and $K$-mover witness on $G_{4K}$ and under distinct qualities.}
Partition the first $4K$ positions of $G_n$ into $H_r=\{B,B+1,B+2,B+3\}$ with $B=4(r-1)$ for $r=1,\ldots,K$. Given $\delta>0$, put $\varepsilon=0$ for equal qualities, or pick $0<\varepsilon<\min\{\frac{1}{20n},\frac{\delta}{2n}\}$ for distinct qualities, setting
\begin{equation}
 (q_{r0},q_{r1},q_{r2},q_{r3})=\varepsilon(-r,\;3K-r,\;3K+r,\;r),\qquad r=1,\ldots,K,\label{eq:distinct-q}
\end{equation}
and $(q_{4K},\ldots,q_{n-1})=\varepsilon(4K+1,\ldots,n)$ when $n>4K$. For $\varepsilon>0$, all $n$ qualities are pairwise distinct, $\max_j q_j-\min_j q_j=\varepsilon(n+K)<2\varepsilon n<\delta$, and $|q_i-q_j|\le\varepsilon(n+K)<\frac{1}{10}<1\le |x_i-x_j|$ for all $i\ne j$, guaranteeing top-reachability. Within block $H_r$, $q_{r0}-q_{r3}=-2\varepsilon r=q_{r1}-q_{r2}$ merges the central cutpoints at $d_{03}=d_{12}=B+1.5-\varepsilon r$, while $\frac{1}{2}|q_i-q_j|<\frac{1}{20}$ preserves the strict order of all five block cutpoints and surjectivity onto $\mathcal D_4$.

To check Condition~\eqref{eq:dir-D} across the core $4K$ jobs in block-relative coordinates ($H_r=\{0,1,2,3\}$), note that $|q_i-q_j|<|x_i-x_j|$ makes both $x_i+q_i$ and $x_j-q_j$, and hence $d_{ij}=\frac{1}{2}((x_i+q_i)+(x_j-q_j))$, strictly increasing in $i$ and $j$:
\begin{itemize}[leftmargin=1.8em,nosep]
\item For a left outside job $z\le -1$, having $z\succ_R 3$ gives $t<d_{z,3}<d_{i,3}$ for $i\in\{0,1,2\}$, making $3$ block-worst. If $z\succ_R i$ for some $i\in\{0,1,2\}$, monotonicity and \eqref{eq:distinct-q} ($q_{-1}=\varepsilon(r-1)$) yield $t<d_{z,i}\le d_{-1,2}=B+\frac{1}{2}-\frac{1}{2}\varepsilon(3K+1)\le B+\frac{1}{2}-\frac{1}{2}\varepsilon(3K)=d_{0,1}$, forcing $\pi_r(R)=0$.
\item Symmetrically, for a right outside job $z\ge 4$, having $z\succ_R 0$ makes $0$ block-worst, while $z\succ_R i$ for $i\in\{1,2,3\}$ and $q_4=-\varepsilon(r+1)$ yield $t>d_{i,z}\ge d_{1,4}=B+\frac{5}{2}+\frac{1}{2}\varepsilon(3K+1)\ge d_{2,3}$, forcing $\pi_r(R)=5$.
\end{itemize}

For the $K$-mover witness on $4K$ jobs, pick tie-free ideal points in each block $r$ within $0.01$ of $B+0.75$ (projection $1$, job $B+1$ globally first by utility margin over $0.40$), $B+1.25$ (projection $2$, all of $H_r$ above all outside jobs by margin over $0.40$), and $B+1.75$ (projection $3$, all of $H_r$ above all outside jobs). Let $P^*$ assign $(w_{r,0},w_{r,1},w_{r,2},w_{r,3})$ reports at these points with projections $(2,1,3,3)$, and let $Q^*$ move only the $K$ workers $w_{r,0}$ to projection $3$. By Lemma~\ref{lem:local-blocks}\textup{(iii)}, every block has $\beta=0$ at $P^*$ ($\omega_r=(0,1,2,3)$ under $g_1$) and $\beta=1$ at $Q^*$ ($\omega_r=(2,1,3,0)$ under $g_0$). Because $w_{r,1}$ holds her global top choice $B+1$ and the remaining workers rank all of $H_r$ above every outside job, TTC executes zero trades at both profiles, and every mover $w_{r,0}$ strictly improves from $B$ to $B+2$ under her true type-$2$ ranking $1203$.

\medskip\noindent\textbf{Step 3: Extension to $n>4K$ via early pickers.}
When $n>4K$, let $n-4K$ early pickers choose sequentially in fixed order from $G_n$. If the residual $4K$-job set equals $\{0,\ldots,4K-1\}$, run $F_{K,4K}$ on the remaining $4K$ workers' restricted rankings (where Condition~\eqref{eq:dir-D} holds by Step~2), and otherwise assign the remaining $4K$ workers in fixed serial order. Locking early pickers sequentially yields PE. Under $|M(P,Q)|\le K-1$ with weak gains for all $i\in M(P,Q)$, the first early picker changing jobs would face the same available menu at $P$ and $Q$ and strictly lose as a misreporter. Thus all early pickers keep their exact jobs, leaving at most $K-1$ core movers on the same continuation branch, where serial dictatorship or Step~1 gives $F_{K,n}(Q)=F_{K,n}(P)$ (including SP and physical NB at $|M(P,Q)|=1$). Keeping early pickers truthful at distinct ideal points top-ranking the $n-4K$ extra jobs and slightly perturbing core points to avoid new ties preserves the $K$-mover witness.
\end{proof}

\subsection{Minimum coincidences and small-market thresholds}\label{subsec:coincidences}

Combining Theorem~\ref{thm:single-midpoint} with an eight-job two-block layout and the Lifting Lemma (Appendix~\ref{subsec:lifting}, Proposition~\ref{prop:lifting}) pins down the exact minimum number of double coincidences needed for efficiency protection to fail at any size $n\ge 8$.

\begin{corollary}\label{cor:two-coincidences}
Across balanced unit-capacity equal-quality full-line markets of fixed size $n\ge 8$ in which every midpoint is shared by at most two pairs of jobs, the minimum number of coincident midpoints admitting a manipulable deterministic PE, SP, and physical NB rule is two.
\end{corollary}

\begin{proof}
Zero coincidences are safe by Theorem~\ref{thm:primitive}\textup{(i)}, and one double coincidence is safe by Theorem~\ref{thm:single-midpoint}. At $n=8$, take
\[
 x^{\mathrm{dbl}}=(0,1,3,4,\;100,110,130,140),
\]
whose $28$ pairwise midpoints have only two coincidences: $2$ (shared by $(0,3),(1,2)$) and $120$ (shared by $(4,7),(5,6)$), with the other $24$ midpoints pairwise distinct and outside $\{2,120\}$. Because distance $96$ separates the two blocks, Condition~\eqref{eq:dir-D} holds immediately, and Step~1 of Theorem~\ref{thm:hierarchy} at $K=2$ yields a deterministic PE, SP, and physical NB rule $F_{2,8}$ on $x^{\mathrm{dbl}}$. At true ideal points $(1.75,1,2.25,2.25)$ in block~1 and $(117.5,110,122.5,122.5)$ in block~2, all eight distances are distinct, every worker ranks her own block above the other, and projections $(2,1,3,3)$ yield endowments $(0,1,2,3)$. When the first worker in each block misreports $2.25$ and $122.5$, projections $(3,1,3,3)$ switch endowments to $(2,1,3,0)$ with zero TTC trades, strictly reducing the two movers' true distances from $1.75$ to $1.25$ and from $17.5$ to $12.5$. For each $n>8$, inductively append a job at $e\notin X\cup\{x_j+x_k-x_i:i,j,k\text{ existing},\,j<k\}$, adding zero new coincidences while Proposition~\ref{prop:lifting} preserves PE, SP, physical NB, and the strict two-mover gain.
\end{proof}

Finally, let $n^*$ denote the smallest population size $n$ admitting some balanced unit-capacity equal-quality full-line layout with a manipulable deterministic PE, SP, and physical NB rule, and let $m^*$ denote the smallest $m$ for which the equally spaced grid $G_m$ admits such a rule. Proposition~\ref{prop:lifting} lifts any counterexample at size $n$ to every larger superset of locations, ensuring failure for all $n\ge n^*$ and all $G_m$ with $m\ge m^*$. Universal safety at $n\le 4$ (Theorems~\ref{thm:primitive}\textup{(i)} and~\ref{thm:single-midpoint}) together with failure on $G_8$ (Theorem~\ref{thm:hierarchy} at $K=2$) bounds these thresholds by
\[
 5\le n^*\le m^*\le 8.
\]

\section{Conclusion}\label{sec:conclusion}

Recognizing strategy-proofness plus physical non-bossiness as strong one-mover group strategy-proofness places individual and coalitional incentives on a single verification scale. Without Pareto efficiency, whether the first rung collapses the entire hierarchy depends solely on whether two workers' effective intervals span simultaneous reversals, and extending rules to rectangle rankings preserves arbitrary feasibility constraints on the safe side. Imposing profilewise Pareto efficiency on balanced, full-line, top-reachable markets neutralizes any single double cutpoint across populations of arbitrary size, yet narrow preference windows or large vertical quality tiers reopen two-mover collusion along exact geometric and occupancy boundaries.

Once multiple symmetric segments coexist on equally spaced grids---or under arbitrarily close, pairwise distinct public qualities preserving within-block symmetry---no bounded-mover test can substitute for full group strategy-proofness. Even though every four-job block is completely group strategy-proof in isolation under Pareto efficiency, coupling blocks around a directed ring via a shared one-bit endowment signal prior to market-wide Top Trading Cycles produces efficient rules that leave assignments invariant under all $(K-1)$-mover weak gains while failing at $K$ movers. Consequently, minimum manipulation size is a mechanism-level design choice on a fixed grid market, and uniform verification across efficient rules requires inspecting at least $\lfloor n/4\rfloor$ misreporters.

Two structural questions follow naturally from these boundaries. Within complete-eligibility distance markets, classifying which multi-coincidence geometries remain protected by Pareto efficiency versus admit cross-block signal coupling---including pinning down the exact finite thresholds between five and eight jobs and testing whether a single pure triple midpoint is safe---remains open. Beyond complete eligibility, extending bounded-mover verification to hierarchical or nested job-eligibility structures is a natural direction for future work.

\appendix
\numberwithin{theorem}{section}
\numberwithin{proposition}{section}
\numberwithin{lemma}{section}
\numberwithin{corollary}{section}
\numberwithin{equation}{section}
\numberwithin{table}{section}

\section{Half-line intercept ties on effective intervals}\label{app:ties}

Appendices~\ref{app:ties}--\ref{app:hierarchy} supply all technical proofs omitted from Sections~\ref{sec:no-pe}--\ref{sec:hierarchy}. This first appendix establishes the distinct-intercept perturbation on effective intervals invoked in Theorem~\ref{thm:primitive} and Proposition~\ref{prop:extension}.

Recall from Section~\ref{subsec:primitive} that $v_{ij}(t)=\min\{A_{ij}-t,\,B_{ij}+t\}$ with $A_{ij}=q_{ij}+x_j$ and $B_{ij}=q_{ij}-x_j$. Pairs $x_j<x_k$ with $A_{ij}=A_{ik}$ tie on $[x_k,\infty)$, deleting the closed half-line from each tied $A$-group's second-smallest location rightward. Symmetrically, pairs with $B_{ij}=B_{ik}$ tie on $(-\infty,x_j]$, deleting the closed half-line from each tied $B$-group's second-largest location leftward. Intersecting the complements of all deleted closed half-lines yields $(L_i,U_i)$ and $I_i^{\mathrm{eff}}=I_i\cap(L_i,U_i)$ in \eqref{eq:eff-interval}.

\begin{lemma}\label{lem:ties}
For each worker $i\in N$, replace $I_i$ by her effective interval $I_i^{\mathrm{eff}}=I_i\cap(L_i,U_i)$. There exist perturbed intercepts $(\tilde A_{ij},\tilde B_{ij})_{j\in J}$ with all $\tilde A_{ij}$ pairwise distinct and all $\tilde B_{ij}$ pairwise distinct---inducing virtual coordinates $\tilde x_{ij}=(\tilde A_{ij}-\tilde B_{ij})/2$ in the same strict left-to-right order over $J$ as $(x_j)_{j\in J}$ and $\tilde q_{ij}=(\tilde A_{ij}+\tilde B_{ij})/2$---such that
\[
 \tilde q_{ij}-|t-\tilde x_{ij}|=\min\{\tilde A_{ij}-t,\,\tilde B_{ij}+t\}=v_{ij}(t)\qquad\text{for all }t\in(L_i,U_i)\text{ and }j\in J,
\]
identically preserving $D_i$ and all genuine reversals inside $(L_i,U_i)$ and transferring Theorem~\ref{thm:primitive} and Proposition~\ref{prop:extension} from the distinct-intercept case.
\end{lemma}

\begin{proof}
Clipping $I_i$ to $I_i^{\mathrm{eff}}=I_i\cap(L_i,U_i)$ before perturbing prevents parameters excluded by half-line ties in $I_i\setminus(L_i,U_i)$ from generating spurious strict rankings. Because $(L_i,U_i)$ is nonempty, no job $j$ can be both a non-leftmost member of a tied $A$-group (forcing $U_i\le x_j$) and a non-rightmost member of a tied $B$-group (forcing $L_i\ge x_j$).

Within each tied $A$-group, increase $A_{ij}$ for every member other than the leftmost by small distinct positive amounts $\eta_{ij}>0$ while keeping $B_{ij}$ fixed. On $(L_i,U_i)$, every such job satisfies $t<U_i\le x_j$, so $B_{ij}+t<A_{ij}-t<A_{ij}+\eta_{ij}-t$. Symmetrically, within each tied $B$-group, increase $B_{ij}$ for every member other than the rightmost by small distinct positive amounts $\xi_{ij}>0$ while keeping $A_{ij}$ fixed, so $t>L_i\ge x_j$ on $(L_i,U_i)$ gives $A_{ij}-t<B_{ij}+t<B_{ij}+\xi_{ij}+t$. Choosing $\eta_{ij},\xi_{ij}>0$ sufficiently small preserves all strict inter-group inequalities among $A$ and among $B$ as well as the strict index order of $\tilde x_{ij}=(\tilde A_{ij}-\tilde B_{ij})/2$, keeping $\min\{\tilde A_{ij}-t,\,\tilde B_{ij}+t\}\equiv v_{ij}(t)$ throughout $(L_i,U_i)$.

Under worker-specific qualities $q_{ij}$, $(\tilde x_{ij},\tilde q_{ij})$ may depend on $i$, which is harmless for Proposition~\ref{prop:extension} and Theorem~\ref{thm:primitive}\textup{(i)} because $\mathcal R_i$, Lemma~\ref{lem:contain}, and the worker-by-worker extension rely solely on worker $i$'s own intercepts $(\tilde A_{ij},\tilde B_{ij})$ and their common left-to-right index order over $J$. Under common public qualities $q_j$, $(L_i,U_i)=(L,U)$ and $(\tilde x_j,\tilde q_j)$ are common across all workers, transferring Theorem~\ref{thm:primitive}\textup{(ii)} as well.
\end{proof}

\section{Localization, completion, and transfer for a single double cutpoint}\label{app:single-midpoint}

This appendix establishes two-mover crossed-square localization, coupled single-peaked completion, chain-product equivalence, and public-quality transfer supporting Theorem~\ref{thm:single-midpoint} and Corollary~\ref{cor:heterogeneous}. Consider a balanced unit-capacity market ($n\ge 4$ workers and ordered jobs $1<\cdots<n$) with full-line strict rankings and a unique double cutpoint $m=d_{ad}=d_{bc}$ shared by $a<b<c<d$, with all other cutpoints distinct. Let $L$ and $R$ be the adjacent full-line rankings immediately left and right of $m$. A crossed square fixes the other $n-2$ workers' reports and lets two active workers vary over $\{L,R\}$ so that each switches jobs along both edges, using $(a,d)$ on one edge and $(b,c)$ on the other.

\begin{proposition}\label{prop:localization}
Under equal qualities or top-reachable common public qualities with at most one double cutpoint \textup{(}and no higher coincidence\textup{)}, a deterministic SP and physical NB rule $f$ violates strong group strategy-proofness if and only if it contains a crossed square. Every crossed square admits a diagonal move making both active workers strictly better off.
\end{proposition}

\begin{proof}
Along any adjacent edge reversing one or two disjoint pairs, SP and physical NB imply that either the complete assignment is constant or the mover switches within a single reversing pair, receiving her preferred member at each endpoint. In a crossed square, starting at the corner where both active workers hold outer jobs in $(a,d)$ and jointly switching reports moves both into the inner pair $(b,c)$, which strictly dominates $(a,d)$ under both $L$ and $R$.

Conversely, suppose $f$ contains no crossed square. Perturb one job location slightly (avoiding finitely many proper hyperplanes) to split $m$ into two distinct single cutpoints while preserving the order of all other cutpoints. The perturbed full-line domain inserts one intermediate ranking $M$ between $L$ and $R$, reversing exactly one of $(a,d)$ and $(b,c)$. Insert $M$ one worker at a time: when enlarging $i$'s domain, fix others' reports and assign $M$ the original full assignment attached to $M$'s favorite job in $i$'s old menu. Because $(a,d)$ and $(b,c)$ form disjoint adjacent blocks in $L,M,R$ and the highest block meeting $i$'s menu is unchanged, $M$ copies either $L$ or $R$.

Along any adjacent edge of another worker $j$, if either $i$-column is constant or both switch across the same pair, the new $j$-edge copies an old $j$-edge. Otherwise the two $i$-columns use disjoint pairs, so both old $j$-edges change $i$'s job and hence (by physical NB) change $j$'s job. Because the old $(i,j)$-square is uncrossed, both old $j$-edges use the same pair, giving $j$ identical jobs across both old layers at each endpoint, so the new $j$-edge switches along that same pair. Since every comparison reverses at most once along the full-line chain, transitivity gives SP and equal endpoint jobs force every intermediate step constant, giving physical NB.

We verify that inserting $M$ for $i$ cannot create a first crossed square for two other workers $j,k$ crossing $m$. Fix remaining reports and inspect $\{L,M,R\}\times\{L,R\}^2$, supposing the $i=M$ face is crossed while all old faces are uncrossed. In any crossed square for $(j,k)$, both $j$ and $k$ hold one job from $\{a,d\}$ and one from $\{b,c\}$ at opposite corners of each diagonal. If an old layer ($i=L$ or $i=R$) agreed with $i=M$ on both corners of a diagonal, neither edge of either two-step path on that old layer could be constant (else NB would force the next edge to jump between $\{a,d\}$ and $\{b,c\}$), making that old layer crossed. Thus no $i$-column is constant and opposite corners of both diagonals of $i=M$ copy opposite old layers, so the copied layer ($L$ or $R$) depends solely on one active bit, say $j$ (up to swapping $j,k$), taking opposite values on $j=L$ and $j=R$.

One $j$-row therefore switches $i$ during $L\to M$ and the other switches $i$ during $M\to R$ across disjoint pairs. On old layer $i=L$, worker $i$ holds the left member ($a$ or $b$) of her $j=L$ pair at both $(L,L,k)$ ($k\in\{L,R\}$) and the other member of $\{a,b\}$ at both $(L,R,k)$. Because $i$'s job changes along both $j$-edges $(L,L,k)\to(L,R,k)$, physical NB forces $j$ to switch jobs along both $j$-edges of layer $i=L$. If row $j=L$ is copied onto $i=M$, worker $j$ takes $\{a,b\}$ across $(L,L,L)$ and $(L,L,R)$, whereas if row $j=R$ is copied onto $i=M$, worker $j$ takes $\{c,d\}$ across $(L,R,L)$ and $(L,R,R)$ and switching back along both $j$-edges again gives $j$ jobs $\{a,b\}$ across $(L,L,L)$ and $(L,L,R)$. Either way, $j$ takes both $\{a,b\}$ across $(L,L,L)$ and $(L,L,R)$ while $i$ holds a fixed member of $\{a,b\}$, colliding at $(L,L,L)$ or $(L,L,R)$. Iterating across all workers extends $f$ to a no-coincidence domain, where Theorem~\ref{thm:primitive}\textup{(i)} yields strong GSP.
\end{proof}

Call the simultaneous reversal of $(a,d)$ and $(b,c)$ the \emph{double event} $D$, and each single pair reversal $(u,v)$ ($u<v$) an \emph{ordinary event}. For any ranking $R$, let $I(R)=\{(u,v):u<v\text{ and }v\succ_R u\}$. Form the quotient poset $(\mathcal Q,\le_{\mathcal Q})$ from the coordinatewise order $(u,v)\le(u',v')\iff(u\le u'\text{ and }v\le v')$ on pairs $u<v$ by identifying $(a,d)$ with $(b,c)$ as $D$ and taking the transitive closure. Because any single-double-cutpoint full-line realization assigns strictly increasing cutpoints to distinct elements of $\mathcal Q$ respecting coordinatewise order, the strict relation $<_{\mathcal Q}$ is acyclic and $\le_{\mathcal Q}$ is a partial order. Recall that $\mathcal C$ consists of all strict single-peaked rankings on $1<\cdots<n$ satisfying $a\succ d\iff b\succ c$.

\begin{lemma}\label{lem:event-swap}
Let $X,Y\in\mathcal Q$ be incomparable events \textup{(}hence having disjoint job supports\textup{)} appearing consecutively in a linear extension of $\mathcal Q$, yielding adjacent rankings $(00,10,11)$ along the induced maximal chain of $\mathcal C$. Replacing $10$ by $01$ for one worker $i$ \textup{(}assigning $01$ the original label of its favorite job in $i$'s old menu at fixed reports of others\textup{)} preserves SP, physical NB, profilewise PE, and the existence or nonexistence of crossed squares, and is invertible.
\end{lemma}

\begin{proof}
Because $X$ and $Y$ act on disjoint adjacent job blocks, the highest block meeting $i$'s menu is invariant across $(00,10,01,11)$, so each $i$-column changes at most once across $00\to 11$ and $01$ copies either $00$ (if the column switches during $X$) or $11$ (if during $Y$). For PE at $01$, choose $00$ as source when $i$'s assigned job $h$ lies in $\mathrm{supp}(X)$, $11$ when $h\in\mathrm{supp}(Y)$, and either endpoint otherwise: $U_{01}(h)=U_{\text{source}}(h)$ identically while others' reports match, transferring PE. Along any adjacent edge of $j\ne i$, if either $i$-column is constant or both use the same event, the new $j$-edge copies an old $j$-edge. Otherwise the two $i$-columns use disjoint events, forcing all three old layers $(00,10,11)$ to move $j$, and adjacent layers share a stationary-column corner, pinning all three old $j$-edges (and the new $j$-edge) to the same reversing pair of $j$. Deleting $10$ preserves $i$'s menus and labels (giving invertibility), and transitivity along the chain gives SP and physical NB.

Suppose the old rule has no crossed square. If $i$ is active in a new crossed square, commuting $D$ past a disjoint event leaves $D$'s four corners identical. Suppose instead $i$ is a bystander at $01$ and $(j,k)$ form a crossed square on $\{01\}\times\{L,R\}^2$ while neither $00$ nor $11$ is crossed. By the diagonal argument of Proposition~\ref{prop:localization}, no $(00\to 11)$ column on $\{L,R\}^2$ is constant and the endpoint layer copied by $01$ depends on only one bit: up to swapping $j$ and $k$, one $j$-row of $01$ ($j=b_0\in\{L,R\}$) copies $00$ (switching during $X$, so $i$'s job at $00$ lies in $\mathrm{supp}(X)$) and the opposite row ($j=\bar b_0$) copies $11$ (switching during $Y$, so $i$'s job at $00$ lies in $\mathrm{supp}(Y)$).

On old layer $00$, disjointness $\mathrm{supp}(X)\cap\mathrm{supp}(Y)=\varnothing$ implies $i$'s job changes along both $j$-edges $(00,L,b_k)\to(00,R,b_k)$, so physical NB forces $j$ to switch along some pair $P_{b_k}\in\{(a,d),(b,c)\}$ for each $b_k\in\{L,R\}$. Because row $j=b_0$ of $01$ copies row $j=b_0$ of $00$ and $(j,k)$ is crossed at $01$, worker $j$'s jobs at $(00,b_0,L)$ and $(00,b_0,R)$ are $\{a,b\}$ (if $b_0=L$) or $\{c,d\}$ (if $b_0=R$), forcing $P_L\ne P_R$. Consequently, $j$'s job changes along both $k$-edges $(00,L,L)\to(00,L,R)$ ($a\leftrightarrow b$) and $(00,R,L)\to(00,R,R)$ ($d\leftrightarrow c$), so physical NB forces $k$ to switch jobs along both $k$-edges of $00$. Because $00$ is uncrossed while $P_L\ne P_R$, both $k$-edges on $00$ must use the same pair $T\in\{P_L,P_R\}$. Pick $b\in\{L,R\}$ with $P_b=T$. At corner $(00,b,b)$, both $j$ and $k$ receive the $b$-preferred job of $T$, violating unit capacity. Invertibility gives the converse.
\end{proof}

\begin{proposition}\label{prop:completion}
\leavevmode
\begin{enumerate}[label=\textup{(\roman*)},nosep]
\item A strict ranking $R$ belongs to $\mathcal C$ if and only if $I(R)$ is a lower set of $(\mathcal Q,\le_{\mathcal Q})$.
\item Every deterministic PE, SP, and physical NB rule $f$ on the full-line single-double-midpoint domain extends uniquely to a deterministic PE, SP, and physical NB rule $\hat f$ on $\mathcal C^n$ preserving all original assignments.
\end{enumerate}
\end{proposition}

\begin{proof}
For~(i), on any triple $u<v<w$, single-peakedness implies $(w\succ u\implies v\succ u)$ and $(w\succ v\implies w\succ u)$, generating the coordinatewise order. Conversely, any lower set induces only $\varnothing$, $\{(u,v)\}$, $\{(u,v),(u,w)\}$, or $\{(u,v),(u,w),(v,w)\}$ on $u<v<w$, guaranteeing transitivity and single-peakedness, while merging $(a,d)$ and $(b,c)$ enforces $a\succ d\iff b\succ c$.

For~(ii), every lower set $I$ of $\mathcal Q$ sits on a maximal chain of $\mathcal C$ induced by a linear extension of $\mathcal Q$, and any two linear extensions are connected by adjacent swaps of incomparable events (which have disjoint supports because events sharing a job are comparable in $\mathcal Q$). Enlarge one worker $i$ at a time by assigning every $R\in\mathcal C$ the original label of its favorite job in $i$'s old menu. Picking a maximal chain through $R$ and applying Lemma~\ref{lem:event-swap} step by step keeps menus and labels invariant and transfers PE and other workers' adjacent-edge SP and NB. Connecting any $I_1,I_2\in\mathcal C$ via $I_1\to I_1\cap I_2\to I_2$ crosses each event at most once, giving global SP and physical NB by transitivity. Uniqueness holds because every job ranks strictly first somewhere along every maximal chain of $\mathcal C$ (the peak shifts by at most one adjacent job per step from $1$ to $n$), pinning every slice's menu and labels.
\end{proof}

\begin{proposition}\label{prop:chain-equiv}
For any maximal chains $(C_1,\ldots,C_n)$ in $\mathcal C$ generated by linear extensions of $\mathcal Q$, restriction defines a bijection between deterministic SP and physical NB rules on $\mathcal C^n$ and on $\prod_{i=1}^n C_i$ that preserves profilewise PE and strong group strategy-proofness. The same holds for any intermediate domains $C_i\subseteq D_i\subseteq\mathcal C$, proving Corollary~\ref{cor:heterogeneous}.
\end{proposition}

\begin{proof}
Because every job ranks strictly first somewhere along each $C_i$, the menu extension of Proposition~\ref{prop:completion}\textup{(ii)} applies identically starting from $\prod_i C_i$, establishing the bijection and PE preservation. Crossed-square localization (Proposition~\ref{prop:localization}) also holds on $\prod_i C_i$: splitting $D$ into two single events yields unmerged single-peaked chains that extend by adjacent swaps to the full single-peaked product $\mathcal S^n$. On $\mathcal S^n$, every deterministic SP and physical NB rule is strongly GSP: for any mover from $x$ to $y\succeq_{P_i}x$, take $S\in\mathcal S$ ranking $x$ first if $x=y$, or ranking $y$ first, walking monotonically to $x$, and appending remaining jobs from the placed interval's two sides if $y\succ_{P_i}x$, giving $U_S(y)=\varnothing$ and $U_S(x)\subseteq U_{P_i}(x)$ and eliminating all movers by retention.

Given a strong GSP breach of $\hat f$ on $\mathcal C^n$, pick a maximal chain $C'_i$ through each worker's truthful report and replace each mover's terminal report by one in $C'_i$ top-ranking her terminal job. Then $\hat f|_{\prod C'_i}$ breaches strong GSP and contains a crossed square, and adjacent swaps (Lemma~\ref{lem:event-swap}) to $C_i$ preserve the crossed square on $\hat f|_{\prod C_i}$. Uniqueness on $C_i\subseteq D_i\subseteq\mathcal C$ forces $f=\hat f|_{\prod D_i}$ and proves Corollary~\ref{cor:heterogeneous}.
\end{proof}

\begin{proposition}\label{prop:public-transfer}
In a balanced unit-capacity full-line market with top-reachable common public qualities \textup{(}$|q_j-q_k|<|x_j-x_k|$ for all $j\ne k$\textup{)} and a unique double cutpoint shared by $a<b<c<d$ \textup{(}all other cutpoints distinct\textup{)}, a manipulable deterministic PE, SP, and physical NB rule exists if and only if one exists under equal qualities with the same size $n$ and supporting indices $a<b<c<d$.
\end{proposition}

\begin{proof}
Under $|q_j-q_k|<|x_j-x_k|$, $A_j=q_j+x_j$ strictly increases and $B_j=q_j-x_j$ strictly decreases in $j$, so $d_{jk}=(A_j-B_k)/2$ strictly increases in $j$ and $k$. Two pairs sharing a cutpoint are therefore nested ($a<b<c<d$), and both the public-quality domain and an equal-quality domain with supporting indices $a<b<c<d$ (placing $a,b,c,d$ at $0,1,3,4$ and inserting remaining jobs generically in the five intervals) form maximal chains of $\mathcal C$ generated by linear extensions of $\mathcal Q$. Proposition~\ref{prop:chain-equiv} yields the equivalence.
\end{proof}

\section{Proofs of the sharpness boundaries in Section~\ref{subsec:fragility}}\label{app:fragility}

This appendix provides complete proofs for the three sharpness results stated in Section~\ref{subsec:fragility}: Proposition~\ref{prop:four-breakpoint} (four-job window breakpoint and bounded support), Proposition~\ref{prop:one-restricted} (existential single-worker interval restriction), and Proposition~\ref{prop:tiers} (common two-job vertical tiers).

\subsection{Proof of Proposition~\ref{prop:four-breakpoint}}\label{subsec:four-breakpoint}

Label the four equal-quality one-seat jobs at $(0,4,6,10)$ as $a,b,c,d$. Along $\mathbb R$ (excluding ties), the six strict distance rankings from left to right are
\[
 0:abcd,\quad 1\,(=E):bacd,\quad 2\,(=L):bcad,\quad 3\,(=R):cbda,\quad 4\,(=F):cdba,\quad 5:dcba.
\]

\begin{proof}[Proof of Proposition~\ref{prop:four-breakpoint}]
\noindent\textbf{Failure on $\{L,R\}$.}
When $\mathcal R(I)=\{L,R\}$ (for instance $I=[4.5,5.5]$), assign workers~$1$ and~$2$ by
\begin{equation}
\begin{array}{c|cc}
 & \text{worker 2: }L & \text{worker 2: }R\\ \hline
\text{worker 1: }L &(b,a)&(a,d)\\
\text{worker 1: }R &(c,b)&(d,c)
\end{array}\label{eq:four-bad}
\end{equation}
and let worker~$3$ pick her reported favorite from the two remaining jobs while worker~$4$ receives the residual job. Each active worker chooses from a two-job menu independent of her own report, worker~$3$ picks from a residual menu, and worker~$4$ is passive, establishing SP and physical NB. Because both $L$ and $R$ rank $\{b,c\}$ strictly above $\{a,d\}$ and within each pair either both active workers or worker~$3$ receive their favorite, the rule is profilewise PE. At truthful $(L,R)$, workers~$1$ and~$2$ move from $(a,d)$ to $(c,b)$ by jointly reporting $(R,L)$, strictly improving both.

\medskip\noindent\textbf{Safety whenever $E$ or $F$ is also admissible.}
If $L\notin\mathcal R(I)$ or $R\notin\mathcal R(I)$, Theorem~\ref{thm:primitive}\textup{(i)} gives strong GSP without PE. Assume $\{L,R\}\subseteq\mathcal R(I)$ and, by reflection if needed, $E\in\mathcal R(I)$, so $\{1,2,3\}\subseteq\mathcal R(I)$. Write $B(p,h)=\{s\in\{0,\ldots,5\}:U_s(h)\subseteq U_p(h)\}$ for the full-chain retention intervals:
\[
\begin{array}{c|cccc}
 p&a&b&c&d\\ \hline
 0&0&0\text{--}2&0\text{--}4&0\text{--}5\\
 1&0\text{--}1&1\text{--}2&0\text{--}4&0\text{--}5\\
 2&0\text{--}2&1\text{--}2&2\text{--}4&0\text{--}5\\
 3&0\text{--}5&1\text{--}3&3\text{--}4&3\text{--}5\\
 4&0\text{--}5&1\text{--}5&3\text{--}4&4\text{--}5\\
 5&0\text{--}5&1\text{--}5&3\text{--}5&5
\end{array}
\]
Because every $B(p,h)$ is an interval containing $p$, any $p,q\in\mathcal R(I)$ with $B(p,x)\cap B(q,y)\ne\varnothing$ share a report inside the consecutive window $\mathcal R(I)$, eliminating that mover via Proposition~\ref{prop:movers}. Inspection shows $B(p,x)\cap B(q,y)=\varnothing$ for a strictly gaining mover only when $(x,y,p)=(a,c,2)$ with $q\ge 3$ or $(x,y,p)=(d,b,3)$ with $q\le 2$.

Suppose strong GSP fails. Eliminating movers with intersecting retention intervals leaves at least two movers (by SP and NB) and at most two movers (by unit capacity at $a$ and $d$). Replacing their terminal reports by $3$ and $2$ (ranking $c$ and $b$ first) produces an active pair $(A,B)$ on $\{2,3\}^2$ matching \eqref{eq:four-bad} ($U=(2,2)\mapsto(b,a)$, $X=(2,3)\mapsto(a,d)$, $Y=(3,2)\mapsto(c,b)$, $V=(3,3)\mapsto(d,c)$) at fixed bystander reports in $\mathcal R(I)^2$. At $X=(2,3)$, PE restricts the bystander holding $b$ to $\{1,2,3\}$ and the bystander holding $c$ to $\{2,3,4\}$. If the $c$-holder reports $4=cdba$ (when $4\in\mathcal R(I)$) and holds $a$ at $Y$, switching her to $3=cbda$ keeps $c$ first and $a$ last, preserving $(X,Y)$ and the square. If instead she holds $d$ at $Y$, first switch the $b$-holder to $1=bacd$ (keeping $b$ first at $X$ and shrinking $U(a)$ to $\{b\}$ at $Y$), where PE pins $U=badc$ and $V=dcba$ in worker order $(A,B,b\text{-holder},c\text{-holder})$, and then switch the type-$4$ bystander to $3=cbda$ (reversing only $(b,d)$ while she holds $c,c,a\ne d$ at $U,X,V$ and $B$ blocks $d\to b$ at $Y$). Thus a crossed square exists inside $\{1,2,3\}^4\subseteq\mathcal R(I)^4$.

Over all ordered active pairs and bystander profiles in $\{1,2,3\}^2$ realizing this crossed square on $\{2,3\}^2$, pick one minimizing the number of bystanders reporting $3$. No bystander $k$ can report $3$: switching $k$ from $3$ to $2$ preserves $V$ ($(A,B)=(d,c)$), so $U'=U$ would preserve the square with fewer $3$s, whereas $U'\ne U$ forces either $U_k=c,U'_k=b$ (making $A$ switch $a\to d$ on $U'\to Y'$, $Y_k=d,Y'_k=a$, and $(k,A)$ a crossed square at $B=2$) or $U_k=d,U'_k=a$ (making $B$ switch $b\to c$ on $U'\to X'$, $X_k=c,X'_k=b$, and $(B,k)$ a crossed square at $A=2$). Both cases displace an active worker into the bystanders at report $2\ne 3$, reducing the number of bystanders at $3$. Hence both bystanders report in $\{1,2\}$.

Write $X=adbc$ in worker order $(A,B,D,C)$. Because $1=bacd$ ranks $a\succ c$, PE at $X$ against $A$ (holding $a$ at $2=bcad$) forces $C$ to report $2$. Switch $C$ from $2$ to $1$ (reversing only $(a,c)$), writing primes after the move. First, PE at $X'$ against $A$ forces $X'\ne X$ and $X'_C=a$. Second, active workers hold $c$ at $Y$ and $V$, so $Y'=Y$ and $V'=V$. Third, along $X'\to V'$ worker $C$ holds $a$ at $X'$, blocking $A:a\to d$ and forcing $X'=V'=V=dcba$ by NB. Fourth, along $U'\to Y'=(c,b,\ldots)$ we have $U'_A\in\{b,c\}$, so $U'\ne X'$, forcing $B$ to switch $b\to c$ on $U'\to X'$ ($U'_B=b$), $U'_A=c$ by unit capacity, and $U'=Y'=Y$ by NB, which implies $U_C=c$ ($U=badc$) and $Y_C=a$ ($Y=cbda$).

Because $D$ holds $d,b,d,b\ne c$ across $U,X,Y,V$, switching $D$ between $1$ and $2$ preserves all four complete corners. We deduce contradictory outcomes across $B:2\to 3$ at $(1,B,3,1)$:
\begin{itemize}[leftmargin=1.8em,nosep]
\item Setting $D=1$ gives $f(2,2,1,2)=badc$ and $f(2,2,1,1)=cbda$. Retention at $A$'s peak $b$ gives $f(1,2,1,2)=badc$. Switching $C:2\to 1$ from $f(1,2,1,2)=badc$ must move $C:c\to a$ (else $A:1\to 2$ to $f(2,2,1,1)=cbda$ would switch $A:b\to c$, which do not reverse on $1\to 2$), so $C$ holds $a$ at $f(1,2,1,1)$, blocking $A:c\to a$ from $f(2,2,1,1)=cbda$ and forcing $f(1,2,1,1)=cbda$ by NB. Since $U_3(d)=\{c,b\}\subset\{b,a,c\}=U_1(d)$, retention under $D:1\to 3$ yields $f(1,2,3,1)=cbda$, where $B$ holds $b$.
\item Setting $D=2$ gives $f(2,2,2,2)=badc$ and $f(2,3,2,2)=adbc$. Retention under $D:2\to 3$ gives $f(2,2,3,2)=badc$. At $W^*=f(2,3,3,2)$, PE against $C$ at $2=bcad$ forces $D$ to switch $b\to c$ from $f(2,3,2,2)=adbc$ ($W^*_D=c$), and NB along $B:2\to 3$ from $f(2,2,3,2)=badc$ forces $B$ to switch $a\to d$ ($W^*_B=d$). Thus $A$ and $C$ hold $\{a,b\}$ at $W^*$, and since $U_1(b)=\varnothing$ and $U_1(a)\subset U_2(a)$, switching $A$ and $C$ from $2$ to $1$ preserves $f(1,3,3,1)=W^*$, where $B$ holds $d$.
\end{itemize}
Comparing $f(1,2,3,1)$ ($B\mapsto b$) with $f(1,3,3,1)$ ($B\mapsto d$) violates SP for $B$ because $b\succ_3 d$ at $3=cbda$, proving part~(i).

\medskip\noindent\textbf{Bounded-support markets for all $n\ge 4$.}
For $n>4$, place four equal-quality core jobs at $(0,4,6,10)$, append quality-zero one-seat jobs at $20,21,\ldots,n+15$, and assign all workers the common interval $I=[4.5,5.5]$. Every core job dominates every appended job on $I$, and appended jobs share a fixed order. Running \eqref{eq:four-bad} on workers~$1,\ldots,4$ over the core jobs and fixed serial order on workers~$5,\ldots,n$ over the appended jobs preserves PE, SP, physical NB, and the strict two-mover gain.
\end{proof}

\subsection{Proof of Proposition~\ref{prop:one-restricted}}\label{subsec:one-restricted}

\begin{proof}[Proof of Proposition~\ref{prop:one-restricted}]
If all cutpoints are distinct, no worker crosses a simultaneous reversal on any interval, so Theorem~\ref{thm:primitive}\textup{(i)} gives strong GSP without PE. Conversely, suppose some cutpoint $m$ is shared by two distinct pairs. Under top-reachability, $A_h=q_h+x_h$ strictly increases and $B_h=q_h-x_h$ strictly decreases along the axis, so two pairs sharing $m$ are nested ($a<b<c<d$), and their full-line projections form the six-order chain $\mathcal D_4=\{0,\ldots,5\}$ of Section~\ref{subsec:local-blocks} with $2=1203$ and $3=2130$ straddling $m$.

On $\{0,1,2,3\}$ with full-line workers $A,B,C\in\mathcal D_4$ and worker $D$ restricted to a small open interval $I_D$ around $m$ containing no other cutpoint (inducing $\{2,3\}$), let each active worker $i\in\{A,B,C\}$ pick her favorite from menu $M_i$ in Table~\ref{tab:one-restricted-menu}, indexed by the top choices ($\mathrm{top}(r_j)\in\{0,1,2,3\}$) of the other two active workers in alphabetical order, while $D$ receives the residual job.

\begin{table}[!htbp]
\centering
\caption{Four-job menu rule with three full-line workers ($A,B,C$) and one central-window worker ($D$). Left: menus indexed by the top choices (Row, Col) of the other two active workers in alphabetical order. Right: serial-priority PE certificate.}\label{tab:one-restricted-menu}
\smallskip
{\setlength{\tabcolsep}{4.5pt}
\begin{tabular}[t]{@{}cc|cccc@{}}
\toprule
W & Row & $0$ & $1$ & $2$ & $3$ \\
\midrule
$A$ & $0$ & 0123 & 0123 & 0123 & 012 \\
$A$ & $1$ & 0123 & 0123 & 0123 & 012 \\
$A$ & $2$ & 0123 & 03   & 0    & 012 \\
$A$ & $3$ & 012  & 0    & 0    & 012 \\
\midrule
$B$ & $0$ & 3    & 3    & 3    & 123 \\
$B$ & $1$ & 03   & 03   & 03   & 0   \\
$B$ & $2$ & 013  & 0123 & 03   & 0   \\
$B$ & $3$ & 0123 & 023  & 03   & 0   \\
\midrule
$C$ & $0$ & 123  & 123  & 123  & 12  \\
$C$ & $1$ & 3    & 3    & 0123 & 0123 \\
$C$ & $2$ & 3    & 03   & 0123 & 0123 \\
$C$ & $3$ & 123  & 0123 & 0123 & 0123 \\
\bottomrule
\end{tabular}
\hfill
\begin{tabular}[t]{@{}c|cccc@{}}
\toprule
\multicolumn{5}{@{}c@{}}{PE certificate ($A\text{ top}\setminus B\text{ top}$)} \\
\midrule
 & $0$ & $1$ & $2$ & $3$ \\
\midrule
$0$ & \texttt{AAAD} & \texttt{AAAB} & \texttt{AAAB} & \texttt{AAAB} \\
$1$ & \texttt{CCCA} & \texttt{CCCA} & \texttt{AEEA} & \texttt{ABBA} \\
$2$ & \texttt{CCCA} & \texttt{DGCA} & \texttt{DHEA} & \texttt{ABBA} \\
$3$ & \texttt{BAAD} & \texttt{BDAF} & \texttt{BDEF} & \texttt{GBBF} \\
\bottomrule
\end{tabular}
}
\medskip

\parbox{0.98\linewidth}{Notes: In the right panel, each four-letter string indexes $C$'s top choice $0,1,2,3$. Letters denote serial priority orders over $(A,B,C,D)=(0,1,2,3)$: \texttt{A}=0231, \texttt{B}=1230, \texttt{C}=0312, \texttt{D}=2013, \texttt{E}=2310, \texttt{F}=2031, \texttt{G}=1023, \texttt{H}=1203.}
\end{table}

At every profile in $\mathcal D_4^3\times\{2,3\}$, the letter in the right panel of Table~\ref{tab:one-restricted-menu} specifies a serial priority order over $(A,B,C,D)$ whose sequential favorites coincide with the menu selections of $A,B,C$ and leave the residual job to $D$. Whenever $D$ does not pick last---picking second in \texttt{C} or \texttt{E}, or third in \texttt{A}, \texttt{B}, or \texttt{F}---higher-priority picks have already taken exactly one inner job from $\{1,2\}$, leaving the unique remaining inner job alongside outer jobs from $\{0,3\}$, so both $r_D\in\{2,3\}$ choose that inner job identically. Coinciding with a serial dictatorship at every profile guarantees feasibility and profilewise PE.

Each active worker selects from a menu independent of her own report and $D$ is passive, giving SP. Single-crossing on $\mathcal D_4$ makes $\mathrm{top}_{r_i}(M_i)$ monotone in $r_i$, reducing physical NB to job-preserving adjacent steps $s\to s+1$. Steps $1\to 2$ and $3\to 4$ preserve $\mathrm{top}(r_i)$ and all menus. Across peak-changing steps $0\to 1$, $2\to 3$, and $4\to 5$, direct inspection of Table~\ref{tab:one-restricted-menu} confirms that whenever $\mathrm{top}_s(M_i)=\mathrm{top}_{s+1}(M_i)$, any other active worker $\ell$ whose menu changes between $M_\ell$ and $M'_\ell$ either has $\mathrm{top}(r_\ell)\in M_\ell\cap M'_\ell$ or falls into one of three menu pairs keeping $\ell$'s choice invariant: $\mathrm{top}(r_\ell)=2$ ($3\succ 0$) with $\{3\}\leftrightarrow\{0,3\}$ choosing $3$, $\mathrm{top}(r_\ell)=1$ ($0\succ 3$) with $\{0,3\}\leftrightarrow\{0\}$ choosing $0$, or $\mathrm{top}(r_\ell)=0$ ($1\succ 2\succ 3$) with $\{1,2,3\}\leftrightarrow\{1,2\}$ choosing $1$. Hence physical NB holds globally.

Fixing $C$ at $2$ and $D\in\{2,3\}$, truthful $(A,B)=(2,3)$ outputs $(0,3,1,2)$ while $(A,B)=(3,2)$ outputs $(2,1,0,3)$, strictly improving $A$ ($0\to 2$ at $1203$) and $B$ ($3\to 1$ at $2130$). For $n>4$, letting the $n-4$ additional full-line workers pick sequentially first (running Table~\ref{tab:one-restricted-menu} on $\{a,b,c,d\}$ when $\{a,b,c,d\}$ remains, and fixed serial order otherwise) preserves PE, SP, physical NB, and the two-mover gain by the early-picker argument of Theorem~\ref{thm:hierarchy} Step~3.
\end{proof}

\subsection{Proof of Proposition~\ref{prop:tiers}}\label{subsec:tiers}

\begin{proof}[Proof of Proposition~\ref{prop:tiers}]
Every Pareto-efficient assignment seats exactly $m_s$ workers in tier $S_s$, because a vacancy in a higher tier alongside an occupied lower tier would admit a strict upward move, and any assignment realizing occupancies $(m_s)$ precludes tier-changing Pareto improvements.

For sufficiency, suppose some deterministic PE, SP, and physical NB rule $f$ violates strong GSP. By Proposition~\ref{prop:movers} on the commuting domain $D$, start from $P,Q\in D$ with $x=f(P)\ne f(Q)=y$ where every mover $i\in M(P,Q)$ strictly gains ($y_i\succ_{P_i}x_i$). Assign each worker $i$ one binary coordinate for each cutpoint in the interior of $I_i^{\mathrm{eff}}$ at which one or more within-tier comparisons reverse, and enlarge $D_i$ to the independent binary product $\hat D_i$ (preserving common tier order and any non-reversing tier's fixed order).

Extend $f$ to $\hat f$ one worker at a time. At fixed reports of $N\setminus\{i\}$, SP confines $i$'s attainable menu to a single tier (singleton or two-job), and assigning new reports in $\hat D_i$ their favorite in that menu with its original full assignment preserves $i$'s SP and physical NB and keeps tier occupancies $(m_s)$.

For another worker $j$ and two reports $r_j,r'_j$, if $i$'s menus at $r_j$ and $r'_j$ are constant or depend on the same binary coordinate of $i$, every outcome pair already occurred on $D_i$. If they depend on two distinct cutpoints (hence two distinct two-job tiers) of $i$, then $I_i^{\mathrm{eff}}$ has strict parameters left of both, between them, and right of both, connecting the two $r_j$-outcomes $A_0,A_1$ and two $r'_j$-outcomes $B_0,B_1$ in a three-edge path. Along each edge $i$'s job changes, so physical NB forces $j$'s job to change and SP confines $j$'s two jobs to one common two-job tier across the connected path, making the fourth pair $(A,B)$ satisfy SP and physical NB as well.

Now apply the general product-domain retention principle to $(P,Q)$ on $\prod_i\hat D_i$. If $i\in M(P,Q)$ gains within the same two-job tier $T=\{x_i,y_i\}$ ($y_i\succ_{P_i}x_i$), then $U_{P_i}(y_i)$ consists solely of tiers strictly above $T$, so $U_{P_i}(y_i)\subseteq U_{Q_i}(y_i)$, and replacing $Q_i$ directly by $P_i$ preserves $y$ and removes $i$ from $M(P,Q)$. Every remaining mover $i$ therefore rises to a strictly higher tier. Ensuring $U_{S_i}(x_i)\subseteq U_{P_i}(x_i)$ constrains at most $x_i$'s tier coordinate, and ensuring $U_{S_i}(y_i)\subseteq U_{Q_i}(y_i)$ constrains at most $y_i$'s tier coordinate. Compatible coordinates admit a common $S_i\in\hat D_i$ eliminating $i$, so every surviving mover faces opposite constraints on the same binary coordinate, giving an active double selection $(H_i,L_i)$. At least two movers $i\ne k$ survive. Both occupy positive-occupancy tiers, and $m_s=1$ could occur only at the unique lowest occupied two-job tier (since $C_s\ge 2$), which cannot simultaneously seat both $i$ and $k$ at $x$. Thus $(H_i,L_i)$ and $(H_k,L_k)$ are seat-feasible.

For necessity, given a seat-feasible pair $(H_i,L_i)$ and $(H_k,L_k)$, pick a truthful side of each worker's shared cutpoint and offer each key worker her favorite in $L_\ell$ when her partner reports the truthful side and in $H_\ell$ when her partner reports the opposite side. If the selections share one tier $s$, they occupy $s$ together either on the diagonal ($s=H_i=H_k$ or $s=L_i=L_k$, where opposite truthful sides avoid job collisions) or off the diagonal ($s=H_i=L_k$ or $s=L_i=H_k$, where identical truthful sides avoid collisions). If they share both tiers ($H_i=H_k$ and $L_i=L_k$), opposite truthful sides avoid collisions in both. Completing the remaining $n-2$ workers in fixed serial order among jobs with remaining seats fills every tier to $m_s$ and satisfies PE, SP, and physical NB, while joint misreporting from the truthful sides moves $(i,k)$ from $(L_i,L_k)$ to $(H_i,H_k)$.
\end{proof}

\section{Proofs for the ring hierarchy and lifting}\label{app:hierarchy}

This final appendix proves Lemma~\ref{lem:local-blocks} (local rules $g_0,g_1$ and shared signal $\beta$), Lemma~\ref{lem:no-escape} (multi-mover no-escape), fixed-endowment Shapley--Scarf TTC strong group invariance, and the Lifting Lemma used in Section~\ref{sec:hierarchy}.

\subsection{Proof of Lemma~\ref{lem:local-blocks}}\label{subsec:g0g1-verify}

\begin{proof}[Proof of Lemma~\ref{lem:local-blocks}]
Under $g_0$, every profile runs $\SD(0,1,2)$ or $\SD(0,2,1)$, giving 3-worker injection-PE. Worker $w_0$ always receives her top job in $H$, and keeping her job preserves whether $r_0=5$ (the unique report ranking $3$ first) and thus fixes the continuation order, giving SP and physical NB for $w_0$. At fixed $r_0\ne 5$, $\SD(0,1,2)$ gives SP and physical NB for $w_1,w_2$. At fixed $r_0=5$ ($w_0\mapsto 3$), $w_1$'s priority depends only on $r_2$ (SP and NB for $w_1$), while $w_2$ receives her favorite from the fixed menu $(\{0,1,2\}\setminus\{\mathrm{top}_{r_1}(\{0,1,2\})\})\cup\{2\}$ (giving SP) and retains job~$2$ across $r_2=2\leftrightarrow 3$ only when $\mathrm{top}_{r_1}(\{0,1,2\})\ne 2$, where $w_1$'s pick in $\{0,1\}$ is identical on both sides (giving physical NB).

Under $g_1$, every branch B0--B4 runs a fixed serial dictatorship, giving 3-worker injection-PE and within-branch SP and physical NB. Table~\ref{tab:g1-edges} partitions all $83$ cross-branch adjacent steps $s\to s+1$ ($s\in\{0,\ldots,4\}$) into $20$ rectangular boundary blocks from Definition~\ref{def:g0g1}\textup{(ii)}.

\begin{table}[!htbp]
\centering
\caption{Verification of all $83$ cross-branch adjacent steps $s\to s+1$ of $g_1$. ``Br.'' denotes $\text{B}i\to\text{B}j$, ``Others'' lists fixed reports of the other two active workers in worker-index order (two-digit strings denote pairs), and ``Out.'' is ``$=$'' if the four-worker assignment is unchanged or the mover's old$\to$new job.}\label{tab:g1-edges}
\smallskip
{\setlength{\tabcolsep}{3.8pt}
\begin{tabular}{@{}ccccl|ccccl@{}}
\toprule
W & $s$ & Br. & Others & Out. & W & $s$ & Br. & Others & Out. \\
\midrule
0 & 0 & $0\to1$ & $[1,3]\times[3,4]$ & $=$  & 1 & 2 & $3\to0$ & $51,52$ & $1\to2$ \\
0 & 2 & $0\to2$ & $[4,5]\times[3,5]$ & $1\to2$ & 1 & 3 & $0\to2$ & $35,43,44,45$ & $1\to3$ \\
0 & 3 & $1\to0$ & $[1,3]\times[3,4]$ & $=$  & 1 & 3 & $1\to0$ & $[1,2]\times[3,4]$ & $1\to3$ \\
0 & 4 & $0\to3$ & $[1,2]^2$          & $2\to3$ & 1 & 3 & $1\to2$ & $33,34$ & $1\to3$ \\
0 & 4 & $0\to4$ & $[1,3]\times\{5\}$ & $2\to3$ & 2 & 0 & $0\to3$ & $51,52$ & $=$ \\
0 & 4 & $2\to0$ & $[4,5]\times[3,4]$ & $2\to3$ & 2 & 2 & $0\to1$ & $[1,3]^2$ & $1\to2$ \\
0 & 4 & $2\to4$ & $[4,5]\times\{5\}$ & $2\to3$ & 2 & 2 & $0\to2$ & $[3,4]\times[4,5]$ & $=$ \\
1 & 0 & $0\to1$ & $[1,3]\times[3,4]$ & $0\to1$ & 2 & 2 & $3\to0$ & $51,52$ & $=$ \\
1 & 0 & $0\to3$ & $51,52$            & $0\to1$ & 2 & 4 & $0\to4$ & $\{5\}\times[1,5]$ & $=$ \\
1 & 0 & $0\to4$ & $55$               & $0\to1$ & 2 & 4 & $1\to0$ & $[1,3]^2$ & $2\to3$ \\
\bottomrule
\end{tabular}
}
\end{table}

Evaluating the two serial dictatorships on each row confirms every entry: constant steps preserve the full four-worker assignment, and nonconstant steps $s\to s+1$ switch the mover from $u$ to $v>u$ where $(u,v)$ reverses specifically at $s\to s+1$. Because each pairwise comparison reverses at most once along $0\to\cdots\to 5$, transitivity yields SP and equal endpoint jobs force intermediate steps constant, yielding physical NB. Four-worker PE follows from 3-worker injection-PE, and Theorem~\ref{thm:single-midpoint} at $n=4$ yields 4-worker strong GSP.

To verify $\tilde\beta(g_0)=\tilde\beta(g_1)$, note that under $g_0$, outputs $(2,1,3,0)$ or $(3,1,2,0)$ require $r_0\in\{3,4,5\}$. For $r_0\in\{3,4\}$, $\SD(0,1,2)$ yields $2130$ iff $r_1\in[1,3]$ and $r_2\in[3,5]$, giving $\Omega_A=\{3,4\}\times[1,3]\times[3,5]$. For $r_0=5$ ($w_0\mapsto 3$), $r_2\in[3,5]$ runs $\SD(0,2,1)$ (yielding $3120$ iff $r_1\in[1,5]$) while $r_2\in[0,2]$ runs $\SD(0,1,2)$ (yielding $3120$ iff $r_1\in\{1,2\}$ and $r_2=2$), giving $\Omega_B=(\{5\}\times\{1,2\}\times[2,5])\sqcup(\{5\}\times[3,5]\times[3,5])$. Under $g_1$, B1 hits $\{3\}\times[1,3]\times[3,4]$ ($3120$), B2 outputs $2310$ (zero hits), B3 hits $\{5\}\times[1,2]\times\{2\}$ ($3120$), B4 hits $\{5\}\times[1,5]\times\{5\}$ ($3120$), and default B0 ($\SD(2,0,1)$) hits $2130$ on $[3,4]\times[1,3]\times\{5\}$ and $3120$ on $((\{4\}\times[1,3])\cup(\{5\}\times[1,5]))\times[3,4]$, whose disjoint union equals $\Omega_A\sqcup\Omega_B$. Direct evaluation at $(2,1,3)$ and $(3,1,3)$ confirms part~(iii).
\end{proof}

\subsection{Proof of Lemma~\ref{lem:no-escape}}\label{subsec:no-escape-proof}

\begin{proof}[Proof of Lemma~\ref{lem:no-escape}]
Extended trivially to $\mathcal D_4^4$, $g$ satisfies 4-worker PE, SP, physical NB, and (by Theorem~\ref{thm:single-midpoint} at $n=4$) 4-worker strong GSP. Whenever $g(p)\ne g(q)$, at least one active misreporter must strictly lose under $p$: otherwise a strict gain would breach 4-worker strong GSP, whereas all movers keeping their jobs would allow replacing each mover's $p_i$ and $q_i$ by a report ranking her fixed job first, preserving both distinct assignments at one profile.

Suppose an active mover $w$ strictly loses ($a=g_w(p)\succ_{p_w}g_w(q)=b$) yet possesses a forbidden path: some $z\in H$ with $z\succ_{p_w}a\succ_{p_w}b$ and $z\succ_{q_w}b$ from which a directed envy path in $q$ reaches $\rho=g_{w_3}(q)$ or the job of an active worker $e\ne w$ with $q_e\in\{0,5\}$. Because 3-worker injection-PE prevents active workers from envying $\rho$, the path must reach an extreme active worker $e\ne w$, and $b\to z$ combined with the path cannot cycle by PE at $q$. Let $k$ denote the third active worker.

Assume first $q_e=5$ ($3210$), so $g_e(q)>\rho$. Inspect all four values of $b=g_w(q)$:
\begin{itemize}[leftmargin=1.8em,nosep]
\item When $b=3$, report $q_w=0$ envies $\rho$ (impossible), $q_w=5$ ranks $3$ first (no $z$), and $q_w\in\{1,2,3\}$ envies both $1$ and $2$, leaving no job above $\rho$ for $e$ without a swap against $w$. Only $q_w=4$ remains ($z=2$), forcing $g_k(q)=2$, $g_e(q)=1$, and $\rho=0$, where PE prevents $k$ from envying $3,1$, or $0$, stopping the path at $2$.
\item When $b=2$, $z=3$ is impossible because $3\succ_{p_w}a\succ_{p_w}2$ never occurs in $\mathcal D_4$ ($5=3210$ alone ranks $3\succ 2$, adjacently). Thus $1\succ_{q_w}2$, forcing $g_k(q)=1$, $g_e(q)=3$, and $\rho=0$, where $k$ prefers $1$ to $0$ and $2$ (making $1$ $k$'s peak in $\mathcal D_4$), stopping the path at $1$.
\item When $b=0$, $\rho=1$ forces $q_w=0$ (no $z$), $\rho=2$ forces $g_e(q)=3,g_k(q)=1$ so $z=1$ stops at $k$'s peak $1$, and $\rho=3$ violates $g_e(q)>\rho$.
\item When $b=1$, $\rho=2$ allows only $z=0$, impossible since $0\succ_{p_w}a\succ_{p_w}1$ never occurs in $\mathcal D_4$. Thus $\rho=0$, $z\in\{2,3\}$, $q_w\in\{3,4,5\}$, and $p_w\in\{4,5\}$. The holder of $2$ cannot envy $1$ (reporting in $\{3,4,5\}$), and if $k$ holds $3$ then $e$ holds $2$ ($3\succ_5 2$), forcing $q_k=5$. Thus all three active workers report in $\{3,4,5\}$.
\end{itemize}

In this surviving case ($b=1,\rho=0,p_w\in\{4,5\},q\in\{3,4,5\}^3$), worker $w$'s menu $M_w(q_{-w})$ contains $1$ and excludes $2$ (since $2\succ_{q_w}1$). If $q_w\in\{4,5\}$, it also excludes $3$. If $q_w=3$, then $z=2$ and reaching $q_e=5$ requires the holder of $2$ to report $5$ as well, so both other active workers report $5$. If $3\in M_w(q_{-w})$, reporting $4$ would assign $w$ job~$3$, leaving job~$2$ neither residual nor assignable to a type-$5$ worker without a $(2,3)$ swap against $w$ at $4$ ($2\succ_4 3$). Hence $1\in M_w(q_{-w})\subseteq\{0,1\}$, so reverting $q_w$ to $p_w\in\{4,5\}$ still selects $1$ and preserves $g(q)$ by physical NB.

By reflection ($j\mapsto 3-j$, $s\mapsto 5-s$), a forbidden path to $q_e=0$ occurs only in the disjoint mirror case ($b=2,\rho=3,p_w\in\{0,1\},q\in\{0,1,2\}^3$), where reverting $q_w$ to $p_w$ likewise preserves $g(q)$. Because these two cases are mutually exclusive on $q$ and each assigns $w$ a unique job, at most one strictly losing active mover can have a forbidden path. Reverting a unique strictly losing mover $w$ to $p_w$ would leave $g(p_w,q_{-w})=g(q)\ne g(p)$ with zero strictly losing active movers from $p$, a contradiction.
\end{proof}

\subsection{Fixed-endowment Shapley--Scarf TTC}\label{subsec:ttc-proof}

For completeness \citep{shapleyscarf,bird,sandholtztai}, we include an elementary proof of fixed-endowment TTC invariance used in Theorem~\ref{thm:hierarchy}.

\begin{lemma}\label{lem:ttc}
Fix any bijection $\omega\in\mathrm{Bij}(N,J)$ as initial endowments. At any strict preference profile $P$, define $\TTC(\omega,P)$ by iteratively forming the directed graph in which each remaining worker points to the owner of her favorite remaining job, executing all directed cycles, and removing cleared workers and jobs until none remain. Then $\TTC(\omega,\cdot)$ is well defined, individually rational \textup{(}$\TTC_i(\omega,P)\succeq_{P_i}\omega(i)$\textup{)}, profilewise PE, SP, physical NB, and strongly group invariant: whenever $\TTC_i(\omega,Q)\succeq_{P_i}\TTC_i(\omega,P)$ for every actual misreporter $i\in M(P,Q)$, $\TTC(\omega,Q)=\TTC(\omega,P)$.
\end{lemma}

\begin{proof}
Every remaining vertex has out-degree $1$, guaranteeing at least one directed cycle per round. Cycles are vertex-disjoint, removing one cycle never deletes another simultaneous cycle's top remaining choices (giving order independence), and each worker retains $\omega(i)$ until her departure round (giving individual rationality). Partition $N$ into synchronous clearing rounds $R_1,\ldots,R_T$ at profile $P$, and put $S_t=\bigcup_{s<t}R_s$. Each $i\in R_t$ receives her strict $P_i$-favorite outside $\omega(S_t)$, so induction on $t$ forces any Pareto-dominating bijection $\mu$ to agree with $\TTC(\omega,P)$ on every $R_t$, giving PE.

For strong group invariance, assume $\TTC_i(\omega,Q)\succeq_{P_i}\TTC_i(\omega,P)$ for all $i\in M(P,Q)$ and induct on $t=1,\ldots,T$. Given agreement on $S_t$, we have $\TTC_{S_t}(\omega,Q)=\omega(S_t)$, so no worker in $N\setminus S_t$ can receive any job in $\omega(S_t)$ under $Q$. Take any cycle $C\subseteq R_t$ cleared in round $t$ at $P$, writing $\TTC_i(\omega,P)=\omega(\sigma(i))$ with $\sigma(i)\in C$. Let $t^*(i)$ be $i$'s departure round under $Q$, $t_0=\min_{i\in C}t^*(i)$, and $C_0=\{i\in C:t^*(i)=t_0\}$. For any $i\in C_0$, $\omega(\sigma(i))$ is still available in round $t_0$ under $Q$ and no job in $\omega(S_t)$ can go to $i$ under $Q$. If $i\in M(P,Q)$, weak gain over $i$'s strict $P_i$-favorite outside $\omega(S_t)$ forces $\TTC_i(\omega,Q)=\omega(\sigma(i))$. If $i\notin M(P,Q)$, then $Q_i=P_i$, and since $i$ departs in round $t_0$ under $Q$, cannot receive any job in $\omega(S_t)$, and ranks $\omega(\sigma(i))$ strictly above every other job outside $\omega(S_t)$, worker $i$ points to $\sigma(i)$ in round $t_0$ under $Q$, giving $\TTC_i(\omega,Q)=\omega(\sigma(i))$. Hence $\sigma(i)\in C_0$ for all $i\in C_0$, closing the single cycle $C_0=C$. Taking $|M(P,Q)|=1$ gives SP and physical NB.
\end{proof}

\subsection{Lifting counterexamples to larger markets}\label{subsec:lifting}

\begin{proposition}\label{prop:lifting}
Let $X$ be a finite set of distinct job locations, and let $X'=X\cup\{e\}$ add one location $e\notin X$ and one worker in a balanced unit-capacity market. Suppose restricting any admissible ranking on $X'$ to $X$ yields an admissible ranking on $X$, and let $f$ be a deterministic PE, SP, and physical NB rule on $X$ with a coalitional deviation $(P,Q)$. If the $X'$-domain contains a ranking placing $e$ strictly first and every ranking in $P,Q$ extends to an admissible ranking on $X'$, then $X'$ admits a deterministic PE, SP, and physical NB rule $f'$ preserving $M(P,Q)$ and every original worker's comparison between $P$ and $Q$.

In particular, any counterexample on $X$ lifts to every superset $X'\supset X$ \textup{(}even inserting jobs inside the span of $X$\textup{)} in equal-quality full-line markets, and in top-reachable common public quality markets \textup{(}$|q_j-q_k|<|x_j-x_k|$ for all $j\ne k\in X$\textup{)} keeping $(q_j)_{j\in X}$ fixed. Under equal qualities, choosing $e\notin X\cup\{x_j+x_k-x_i:i,j,k\in X,\,j<k\}$ adds no new coincidences.
\end{proposition}

\begin{proof}
Let the new worker choose her reported favorite job in $X'$: if she selects $e$, run $f$ on original workers' rankings restricted to $X$, and otherwise assign the remaining jobs to original workers in fixed serial order. The new worker always receives her peak and keeping her job fixes the continuation branch and residual set (SP and physical NB for her). At fixed report of the new worker, original workers inherit SP and physical NB from $f$ (moving only $e$ leaves the $X$-projection fixed) or serial dictatorship, and PE holds by locking the new worker's peak first. Keeping the new worker truthful at an $e$-top report and extending $P,Q$ (identically when $P_i=Q_i$) enters the $f$-branch at both endpoints and preserves $(P,Q)$.

Under top-reachable common qualities on $X$, $q_j-q_k\le |q_j-q_k|<|x_j-x_k|\le |e-x_j|+|e-x_k|$ for $j\ne k$ and $|e-x_j|>0$ ensure $\max_{j\in X}(q_j-|e-x_j|)<\min_{k\in X}(q_k+|e-x_k|)$. Picking $q_e$ in this nonempty open interval preserves top-reachability on $X'$, and avoiding finitely many cutpoints involving $e$ supplies the $e$-top ranking and all extensions. Under equal qualities ($q\equiv 0$), avoiding $e=x_j+x_k-x_i$ prevents $\frac{1}{2}(e+x_i)=\frac{1}{2}(x_j+x_k)$, while distinct $x_i$ keep all new midpoints $\frac{1}{2}(e+x_i)$ distinct.
\end{proof}

Top-reachability cannot be dropped in Proposition~\ref{prop:lifting}: on $(0,4,6,10)$ with non-top-reachable public qualities $(0,10,10,0)$, the full-line strict domain is $\{bcad,cbda\}$, which admits a manipulable PE, SP, and physical NB rule (Propositions~\ref{prop:four-breakpoint} and~\ref{prop:tiers}), yet appending a fifth job $e$ at $x_e=11$ with $q_e=1$ ties $d$ and $e$ on $(-\infty,10]$ and collapses the surviving strict domain on $(10,\infty)$ to $\{c\succ b\succ e\succ d\succ a\}$.

\begingroup
\setlength{\bibsep}{0pt}
\setlength{\parskip}{0pt}
\setlength{\itemsep}{0pt}
\setlength{\parsep}{0pt}
\renewcommand{\bibfont}{\raggedright\urlstyle{same}}

\endgroup


\begin{thebibliography}{99}

\bibitem[Alva(2017)]{alva}
Alva, S. (2017).
\href{https://samsonalva.com/PWSP.pdf}{When is manipulation all about the ones and twos?}
Working paper, December 5.

\bibitem[Bade(2019)]{bade}
Bade, S. (2019).
\href{https://doi.org/10.1016/j.jet.2018.12.004}{Matching with single-peaked preferences.}
\emph{Journal of Economic Theory} 180, 81--99.

\bibitem[Barber\`a et~al.(2009)Barber\`a, Berga, and Moreno]{bbm09wp}
Barber\`a, S., D. Berga, and B. Moreno (2009).
\href{https://bse.eu/sites/default/files/working_paper_pdfs/372.pdf}{Individual versus group strategy-proofness: When do they coincide?}
Barcelona GSE Working Paper 372.

\bibitem[Barber\`a et~al.(2010)Barber\`a, Berga, and Moreno]{bbm10}
Barber\`a, S., D. Berga, and B. Moreno (2010).
\href{https://doi.org/10.1016/j.jet.2010.03.006}{Individual versus group strategy-proofness: When do they coincide?}
\emph{Journal of Economic Theory} 145(5), 1648--1674.

\bibitem[Barber\`a et~al.(2016)Barber\`a, Berga, and Moreno]{bbm16}
Barber\`a, S., D. Berga, and B. Moreno (2016).
\href{https://doi.org/10.1257/aer.20141727}{Group strategy-proofness in private good economies.}
\emph{American Economic Review} 106(4), 1073--1099.

\bibitem[Beynier et~al.(2021)Beynier, Maudet, Rey, and Shams]{beynier}
Beynier, A., N. Maudet, S. Rey, and P. Shams (2021).
\href{https://doi.org/10.1007/s10458-021-09503-z}{Swap dynamics in single-peaked housing markets.}
\emph{Autonomous Agents and Multi-Agent Systems} 35(2), article 20.

\bibitem[Bird(1984)]{bird}
Bird, C.~G. (1984).
\href{https://doi.org/10.1016/0165-1765(84)90003-X}{Group incentive compatibility in a market with indivisible goods.}
\emph{Economics Letters} 14(4), 309--313.

\bibitem[Feng et~al.(2024)Feng, Klaus, and Klijn]{fengkk24}
Feng, D., B. Klaus, and F. Klijn (2024).
\href{https://doi.org/10.1016/j.geb.2024.04.010}{Characterizing the typewise top-trading-cycles mechanism for multiple-type housing markets.}
\emph{Games and Economic Behavior} 146, 234--254.

\bibitem[Klaus and Bochet(2013)]{klausbochet}
Klaus, B. and O. Bochet (2013).
\href{https://doi.org/10.1007/s00355-011-0586-6}{The relation between monotonicity and strategy-proofness.}
\emph{Social Choice and Welfare} 40(1), 41--63.

\bibitem[Mandal(2025)]{mandal25}
Mandal, P. (2025).
\href{https://doi.org/10.1016/j.jmateco.2025.103149}{Efficient reallocation of indivisible resources: Pair-efficiency versus {Pareto}-efficiency.}
\emph{Journal of Mathematical Economics} 119, 103149.

\bibitem[Mandal and Roy(2021)]{mandalroy}
Mandal, P. and S. Roy (2021).
\href{https://mpra.ub.uni-muenchen.de/105320/}{Strategy-proof allocation of indivisible goods when preferences are single-peaked.}
MPRA Paper 105320.

\bibitem[Mass\'o and Moreno de Barreda(2011)]{masso}
Mass\'o, J. and I. Moreno de Barreda (2011).
\href{https://doi.org/10.1016/j.geb.2010.12.001}{On strategy-proofness and symmetric single-peakedness.}
\emph{Games and Economic Behavior} 72(2), 467--484.

\bibitem[P\'apai(2000)]{papai}
P\'apai, S. (2000).
\href{https://doi.org/10.1111/1468-0262.00166}{Strategyproof assignment by hierarchical exchange.}
\emph{Econometrica} 68(6), 1403--1433.

\bibitem[Pycia and \"Unver(2017)]{pyciaunver}
Pycia, M. and M.~U. \"Unver (2017).
\href{https://doi.org/10.3982/TE2201}{Incentive compatible allocation and exchange of discrete resources.}
\emph{Theoretical Economics} 12(1), 287--329.

\bibitem[Sandholtz and Tai(2024)]{sandholtztai}
Sandholtz, W. and A. Tai (2024).
\href{https://doi.org/10.1016/j.econlet.2024.111938}{Group incentive compatibility in a market with indivisible goods: A comment.}
\emph{Economics Letters} 243, 111938.

\bibitem[Sato(2013)]{sato}
Sato, S. (2013).
\href{https://doi.org/10.1016/j.jet.2012.12.001}{A sufficient condition for the equivalence of strategy-proofness and nonmanipulability by preferences adjacent to the sincere one.}
\emph{Journal of Economic Theory} 148(1), 259--278.

\bibitem[Satterthwaite and Sonnenschein(1981)]{satterthwaitesonnenschein}
Satterthwaite, M.~A. and H. Sonnenschein (1981).
\href{https://doi.org/10.2307/2297198}{Strategy-proof allocation mechanisms at differentiable points.}
\emph{Review of Economic Studies} 48(4), 587--597.

\bibitem[Shapley and Scarf(1974)]{shapleyscarf}
Shapley, L. and H. Scarf (1974).
\href{https://doi.org/10.1016/0304-4068(74)90033-0}{On cores and indivisibility.}
\emph{Journal of Mathematical Economics} 1(1), 23--37.

\bibitem[Shinozaki(2025)]{shinozaki25}
Shinozaki, H. (2025).
\href{https://doi.org/10.1007/s00355-024-01554-x}{Characterizing group strategy-proof rules in the object allocation problem with money.}
\emph{Social Choice and Welfare} 64(4), 721--764.

\bibitem[Tamura(2022)]{tamura22}
Tamura, Y. (2022).
\href{https://doi.org/10.1007/s00182-022-00803-6}{Object reallocation problems under single-peaked preferences: Two characterizations of the crawler.}
\emph{International Journal of Game Theory} 51(3), 537--565.

\bibitem[Zhang(2020)]{zhang}
Zhang, J. (2020).
\href{https://doi.org/10.1016/j.geb.2019.11.008}{When are efficient and fair assignment mechanisms group strategy-proof?}
\emph{Games and Economic Behavior} 119, 251--266.

\end{thebibliography}
\end{document}